%% file: ms.tex
\pdfoutput=1
\documentclass[ba,preprint]{imsart}
\RequirePackage{amsthm,amsmath,amsfonts,amssymb,bm}
\RequirePackage[authoryear]{natbib}
\RequirePackage[hyphens]{url}
\RequirePackage[colorlinks,citecolor=blue,urlcolor=blue]{hyperref}
\RequirePackage{graphicx,xcolor}
\RequirePackage{booktabs,threeparttable,multirow,array,longtable}

\startlocaldefs
\theoremstyle{plain}
\newtheorem{proposition}{Proposition}
\newcommand{\N}{\mathcal{N}}
\newcommand{\HC}{\mathrm{HC}}
\newcommand{\IG}{\mathrm{IG}}
\newcommand{\doilink}[1]{\href{https://doi.org/#1}{doi:#1}}
\makeatletter
\newcommand{\setval}[2]{\expandafter\gdef\csname val@#1\endcsname{#2}}
\DeclareRobustCommand{\val}[1]{\@ifundefined{val@#1}{\textcolor{red}{\textbf{[missing: #1]}}\@latex@warning{Value #1 is not defined}}{\csname val@#1\endcsname}}
\makeatother
\newif\ifCIND
\newif\ifNP
\newif\ifARstationary
\input{tables/numbers.tex}
\input{tables/numbers_app.tex}
\input{tables/numbers_fig.tex}

\endlocaldefs

\begin{document}

\begin{frontmatter}
\title{Local versus global borrowing of patient-specific treatment effects in series of N-of-1 trials: a Bayesian home--host clustering model}
\runtitle{Home--host clustering for series of N-of-1 trials}
\begin{aug}
\author[A]{\fnms{Md. Abdullah}~\snm{Al-Mamun}\ead[label=e1]{abdullah.al.mamun.stat@gmail.com}\orcid{0000-0003-1012-6347}}
\and
\author[A]{\fnms{Andrew G.}~\snm{Chapple}}
\address[A]{Biostatistics Program, School of Public Health,
Louisiana State University Health Sciences Center\printead[presep={,\ }]{e1}}
\runauthor{Md. A. Al-Mamun and A. G. Chapple}
\pdfsubject{Preprint, Statistics - Methodology}
\end{aug}

\begin{abstract}
When a series of N-of-1 trials is analysed jointly, Bayesian hierarchical models shrink each patient's treatment effect toward a single population mean, pulling patients who respond differently toward the majority. We study a Bayesian home--host clustering model in which each patient's effect either keeps its own value or copies that of another patient, with a proper normal base distribution whose scale is estimated, so that information is shared exactly within clusters and partially between them. A single clustering probability spans the range of borrowing, from the hierarchical model at zero to complete pooling at one. We derive the induced prior on partitions and a Metropolis--Hastings sampler that satisfies detailed balance, verified against exact posteriors. In simulations with \val{n.total} datasets, the clustering model had a lower root mean squared error than the hierarchical model in \val{s2.better.pc03.of80} settings covering rare responders and grouped, continuous and null effects (\val{s2.redall.rare.min}\% to \val{s2.redall.rare.max}\% lower for rare responders), with coverage of 95\% intervals between \val{s2.cov.pc03.min2} and \val{s2.cov.pc03.max2}. It was no more accurate, and under-covered, when clustered effects were compressed into a narrow range. In N-of-1 trials of sildenafil for Raynaud phenomenon in 38 patients, both models found little heterogeneity and no individual responder.
\end{abstract}
\end{frontmatter}

\section{Introduction}
\label{sec:intro}

\enlargethispage{-12pt}N-of-1 trials compare treatments within a single patient over repeated, usually randomized, treatment periods \citep{guyatt1986determining,lillie2011n,duan2013single,kravitz2014nof1guide}. When several patients complete trials with a common protocol, the series can be analysed jointly to estimate both a population effect and patient-specific effects \citep{zucker1997combining,zucker2010individual,schmid2022bayesian}. The standard tool is a Bayesian hierarchical model in which each patient's effect $\beta_i$ is drawn from a common normal distribution. Its posterior mean for $\beta_i$ is a weighted average of the patient's own estimate and the population mean, with the weights set by the between-patient variance $\sigma^2_\beta$.

This form of borrowing is global: every patient is pulled toward the same mean. When most patients have similar effects and a few respond differently, a single $\sigma^2_\beta$ must describe both groups. It is inflated by the responders, so the similar patients are pooled too little, and it is still small enough to pull the responders toward the majority. N-of-1 trials are often run precisely to find such patients \citep{punja2016tapestry}. Borrowing locally, among patients with similar effects, is the natural alternative.

Local borrowing has been developed in other settings. In meta-analysis and in comparisons of institutions, Dirichlet-process mixtures replace the normal random-effects distribution by a discrete random distribution, which groups units with similar effects \citep{ferguson1973bayesian,burr2005bayesian,ohlssen2007flexible}. In basket trials and in analyses that combine several data sources, exchangeability--nonexchangeability and multisource exchangeability models let each stratum borrow only from the strata that resemble it \citep{neuenschwander2016robust,kaizer2018bayesian}. Clustering priors that combine subgroups or treatment arms have been used in adaptive trials \citep{chapple2018subgroup,chapple2023multiarmed}. Much less is known about local borrowing for the patient-specific effects of a series of N-of-1 trials, where each unit is one patient with a few dozen, possibly autocorrelated, observations.

In this paper we study a home--host clustering model for series of N-of-1 trials in which each patient's effect is either a ``home'' value or a copy of another patient's home value. We make three methodological contributions. First, we give the home values a proper normal base distribution with a scale estimated from the data. This matters because the number of home values changes as patients join and leave clusters: under an improper flat prior, the posterior probabilities of clusterings with different numbers of clusters would depend on an arbitrary constant. With a proper base, these probabilities are well defined, the home values are shrunk toward a common mean with an estimated spread, and the model becomes a strict generalization of the hierarchical model, which is the case $p_c=0$ of the clustering probability $p_c$, in which every patient is its own home; at the other end, $p_c=1$ puts all patients in one cluster, which is complete pooling. Second, we derive from detailed balance the Metropolis--Hastings acceptance probabilities of four moves: a home, with all its guests, joins another cluster (cluster move), part of a cluster leaves to form a new one (split), a guest returns home, or a guest switches host. We show that the resulting sampler reproduces exact posteriors computed by enumeration and covers the whole range $0\le p_c\le1$. Third, we characterize the prior induced on partitions, which places negligible mass on a single cluster for any value of $p_c$ that is not close to 1 and, for a given number of clusters, favours clusters of similar size. We then compare the clustering model with the hierarchical model on \val{n.total} simulated datasets, with both models always fitted to the same data, check convergence with multiple chains, and apply the models to a published series of N-of-1 trials of sildenafil for Raynaud phenomenon \citep{roustit2018demand}.

\section{Models}
\label{sec:models}

This section describes the models that we compare. All of them share the outcome model of Section~\ref{sec:outcome}, in which each patient's series depends on a patient-specific mean, a patient-specific treatment effect and nuisance effects of time, block and period that are common to all patients, with either independent or AR(1) errors. The models differ only in the prior on the patient-specific means and treatment effects, that is, in how information is borrowed across patients. In the hierarchical model (Section~\ref{sec:hier}), every patient borrows from the same normal population distribution. In the home--host clustering model (Section~\ref{sec:clust}), patients are grouped into clusters that share a common value, so that each patient borrows mainly from patients with similar effects. That section also shows that the hierarchical model is the case $p_c=0$ of the clustering model and complete pooling the case $p_c=1$, and describes the prior that the clustering model places on partitions of the patients.

\subsection{Outcome model}
\label{sec:outcome}
Let $y_{ik}$ be the $k$-th outcome of patient $i=1,\dots,N$. We use
\begin{equation}
y_{ik} = \mu_i + \beta_i A_{ik} + \alpha t_{ik} + \mathbf{B}_{ik}^{\top}\bm\gamma + \delta P_{ik} + \varepsilon_{ik},
\label{eq:outcome}
\end{equation}
where $A_{ik}\in\{0,1\}$ indicates active treatment, $t_{ik}$ is the day within the treatment period, $\mathbf{B}_{ik}$ holds indicators of blocks $2,\dots,B$, and $P_{ik}$ indicates the second period within a block. The parameter of interest is the patient-specific treatment effect $\beta_i$; $\mu_i$ is the patient's mean under the control condition. The time, block and period effects are common to all patients and are referred to as nuisance effects. Because both treatments are observed on the same days of a period, the within-period time trend is balanced across treatments. Errors are either independent, $\varepsilon_{ik}\sim\N(0,\sigma^2)$, or follow a stationary first-order autoregressive, AR(1), process with coefficient $\rho$ and innovation variance $\sigma^2$ that restarts at the beginning of every treatment period. In the AR(1) case the likelihood is evaluated exactly through the Prais--Winsten transformation \citep{prais1954trend}: within each period the first transformed value is $\sqrt{1-\rho^2}\,x_{1}$ and later values are $x_{s}-\rho x_{s-1}$, applied to the outcome and to every column of the design. The transformed errors are independent $\N(0,\sigma^2)$, and the Jacobian contributes $\tfrac12 n_{\mathrm{per}}\log(1-\rho^2)$ to the log-likelihood, where $n_{\mathrm{per}}$ is the number of treatment periods. All conditional updates below are therefore written for independent errors and apply unchanged to the transformed data.

The nuisance effects $\theta\in\{\alpha,\gamma_2,\dots,\gamma_B,\delta\}$ receive spike-and-slab priors \citep{george1993variable,ishwaran2005spike},
$\theta\mid\zeta_\theta \sim (1-\zeta_\theta)\,\delta_0 + \zeta_\theta\,\N(0,\sigma^2_\theta)$, $\zeta_\theta\sim\text{Bernoulli}(p_\theta)$,
where $\delta_0$ is a point mass at zero, with $p_\theta=0.1$ and $\sigma^2_\theta=1$ throughout. The error variance has prior $p(\sigma^2)\propto 1/\sigma^2$, and $\rho\sim\mathrm{Uniform}(-1,1)$ when AR(1) errors are used.

\subsection{Hierarchical model (global borrowing)}
\label{sec:hier}
The first comparator is
\begin{equation}
\begin{aligned}&\mu_i\sim\N(\tilde\mu,\sigma^2_\mu),\qquad \beta_i\sim\N(\tilde\beta,\sigma^2_\beta),\qquad p(\tilde\mu)\propto p(\tilde\beta)\propto 1,\\ &\sigma_\mu\sim\HC(0,A_\mu),\qquad \sigma_\beta\sim\HC(0,A_\beta),\end{aligned}
\label{eq:hier}
\end{equation}
with half-Cauchy priors on the between-patient standard deviations \citep{gelman2006prior,polson2012half}. We use $A_\mu=5$ and $A_\beta=1$ on the scale of the outcome. As a reference with essentially no pooling we also use model~\eqref{eq:hier} with $\sigma^2_\mu=\sigma^2_\beta=25$ fixed: a prior standard deviation of 5 is large relative to the treatment effects considered here, so that each $\beta_i$ is estimated almost entirely from that patient's own data.

\subsection{Home--host clustering model (local borrowing)}
\label{sec:clust}
For each of $\bm\mu$ and $\bm\beta$ (we describe $\bm\beta$), let $\zeta_i\in\{1,\dots,N\}$. If $\zeta_i=i$, patient $i$ is a \emph{home} with its own value $b_i$; if $\zeta_i=j\neq i$, patient $i$ is a \emph{guest} of home $j$ and $\beta_i=b_j$. Only homes can host, so $\zeta_{\zeta_i}=\zeta_i$ for all $i$. Let $K$ be the number of homes, which is the number of clusters. The prior is
\begin{equation}
\begin{gathered}
p(\bm\zeta)\propto r^{\,N-K},\qquad r=\frac{p_c}{1-p_c},\\
b_h\mid m,\tau \overset{\text{iid}}{\sim}\N(m,\tau^2)\ \ (h:\zeta_h=h),\qquad p(m)\propto1,\qquad \tau\sim\HC(0,A_\tau).
\end{gathered}
\label{eq:clust}
\end{equation}
Each guest therefore contributes a factor $r$ relative to staying home, and $p_c$ is the conditional prior probability of being a guest rather than a home when a candidate host is fixed. We use $A_\tau=5$ for $\bm\mu$ and $A_\tau=1$ for $\bm\beta$, matching the hierarchical model.

The base distribution $\N(m,\tau^2)$ has two roles. It makes the prior of the home values proper, so that the acceptance probabilities of moves that create or remove a home value are well defined (with an improper flat base they contain an arbitrary constant). It also provides shrinkage between clusters: with $\tau$ estimated, home values are pulled toward $m$, exactly as the $\beta_i$ are pulled toward $\tilde\beta$ in the hierarchical model. If all patients are homes ($K=N$), every $\beta_i$ is its own draw from $\N(m,\tau^2)$, and model~\eqref{eq:clust} is model~\eqref{eq:hier} with $m=\tilde\beta$ and $\tau=\sigma_\beta$, including the same priors. This configuration has unnormalized prior weight $r^0=1$; the $N(N-1)$ configurations with exactly one guest (any of the $N$ patients joining any of the other $N-1$) have weight $r$ each; and every other configuration has weight $r^{N-K}$ with $N-K\ge2$. Hence
\begin{equation*}
P(K=N)=\frac{1}{1+N(N-1)\,r+O(r^2)}\;\longrightarrow\;1\qquad\text{as }p_c\to0,
\end{equation*}
because $r\to0$, and the hierarchical model is the special case $p_c=0$ of the clustering model. The proper base is what makes this limit the hierarchical model: with an improper flat prior on the home values, the configuration $K=N$ would give every patient its own unshrunk effect, and the limit $p_c\to0$ would be the no-pooling model instead. Numerically, the sampler for the clustering model with $p_c=0$ or $p_c=10^{-8}$ reproduces the hierarchical posterior to within Monte Carlo error (Section~\ref{app:verify} of the Supplementary Material).

At the other end, $r\to\infty$ as $p_c\to1$, and the configurations with a single home ($K=1$) dominate. By Proposition~\ref{prop:partition} below, the ratio of the prior probabilities of $K=2$ and $K=1$ is $\binom N2 2^{N-2}r^{N-2}/(Nr^{N-1})=(N-1)2^{N-3}/r$, so that
\begin{equation*}
P(K=1)=\frac{1}{1+(N-1)\,2^{N-3}/r+O(r^{-2})}\;\longrightarrow\;1\qquad\text{as }p_c\to1,
\end{equation*}
and $p_c=1$ means $K=1$. All patients then share one value $b$, and because $m$ has a flat prior, $b\mid\tau\sim\N(m,\tau^2)$ leaves $b$ with a flat prior: the model is complete pooling, $y_{ik}=\mu+\beta A_{ik}+$ nuisance effects $+\,\varepsilon_{ik}$, with flat priors on the common $\mu$ and $\beta$. Because $\bm\mu$ and $\bm\beta$ are clustered with the same $p_c$, both the baselines and the treatment effects are pooled. The sampler for the clustering model (Section~\ref{sec:mcmc}) reaches $K=1$ with $p_c=1$ and reproduces the complete-pooling posterior to within Monte Carlo error (Section~\ref{app:verify} of the Supplementary Material). The clustering model thus borrows in two ways: exactly within a cluster, and partially across clusters; $p_c$ moves it from the hierarchical model ($p_c=0$) toward complete pooling ($p_c=1$).

\begin{proposition}[Induced prior on partitions]
\label{prop:partition}
Let $\mathcal C=\{C_1,\dots,C_K\}$ be the partition of $\{1,\dots,N\}$ induced by $\bm\zeta$, with cluster sizes $n_1,\dots,n_K$. Under $p(\bm\zeta)\propto r^{N-K}$,
\[
p(\mathcal C)\propto r^{\,N-K}\prod_{k=1}^{K} n_k,
\qquad
p(K)\propto \binom{N}{K}K^{\,N-K} r^{\,N-K}.
\]
\end{proposition}
\begin{proof}
A partition with cluster sizes $n_k$ arises from $\prod_k n_k$ indicator vectors, one for each choice of home within each cluster, and all have the same prior weight $r^{N-K}$. For $p(K)$, an indicator vector with $K$ homes is determined by choosing the $K$ homes, $\binom{N}{K}$ ways, and assigning each of the $N-K$ guests to one of them, $K^{N-K}$ ways.
\end{proof}

Proposition~\ref{prop:partition} has two practical consequences. First, the prior favours many clusters: for $N=10$ the prior mean of $K$ is $6.9$, $5.4$, $4.5$ and $3.0$ for $p_c=0.1,0.3,0.5,0.9$, and $P(K=1)$ is at most $0.002$ (the prior moves to a single cluster only for $p_c$ close to 1, as shown above); for $N=20$ and $N=38$ with $p_c=0.3$ the prior means are $9.2$ and $15.4$. Second, for a given number of clusters the factor $\prod n_k$ favours clusters of similar size: with $N=10$ and $K=3$, clusters of sizes $(4,3,3)$ receive $36/8=4.5$ times the prior weight of sizes $(8,1,1)$. Because the clustering model also has the shrinkage of the base distribution, a large $K$ does not mean little borrowing: when $\tau$ is small, all home values are close to $m$.

\paragraph{Relation to other partition priors.} Because $r^{N-K}=\prod_k r^{n_k-1}$, Proposition~\ref{prop:partition} can be written as $p(\mathcal C)\propto\prod_{k} c(n_k)$ with $c(n)=n\,r^{\,n-1}$. The home--host prior is therefore a product partition model \citep{hartigan1990partition,quintana2003bayesian}, in which the probability of a partition is a product of cohesions of its clusters. The construction by indicators that point to another patient resembles the distance-dependent Chinese restaurant process \citep{blei2011distance}, but here only homes can host, so that every cluster has exactly one home and links do not form chains. The home--host prior is defined for a fixed number of patients: it is exchangeable, but the prior it implies for a subset of patients is not of the same form, which is natural for a fixed series of N-of-1 trials. Its practical advantages are that the single parameter $p_c$ is the conditional prior probability of joining another patient, and that the moves of Section~\ref{sec:mcmc} follow directly from the indicator representation.

\section{Posterior computation}
\label{sec:mcmc}

Each iteration updates, in order: the nuisance effects, $\sigma^2$, the clustering (or hierarchical) parameters for $\bm\mu$, those for $\bm\beta$, and $\rho$ (AR(1) only). Only $\rho$ and the clustering indicators require Metropolis--Hastings steps; everything else is drawn exactly.

\paragraph{Nuisance effects.} Each $(\zeta_\theta,\theta)$ is drawn from its conditional distribution with $\theta$ integrated out of the slab. With $x$ the column of $\theta$ and $e$ the partial residual,
\[
Q=\frac{x^\top x}{\sigma^2}+\frac1{\sigma^2_\theta},\quad d=\frac{x^\top e}{\sigma^2},\quad
\frac{P(\zeta_\theta=1\mid\cdot)}{P(\zeta_\theta=0\mid\cdot)}=\frac{p_\theta}{1-p_\theta}\,\frac{\exp\{d^2/(2Q)\}}{\sqrt{\sigma^2_\theta Q}},
\]
and, if $\zeta_\theta=1$, $\theta\sim\N(d/Q,1/Q)$. We report Rao--Blackwellized inclusion probabilities (the average of the conditional probability above).

\paragraph{Variances.} $\sigma^2\mid\cdot\sim\IG(n/2,\ \mathrm{RSS}/2)$, where $n$ is the number of observations and RSS the residual sum of squares. Each half-Cauchy scale $s\sim\HC(0,A)$ is written as $s^2\mid a\sim\IG(1/2,1/a)$, $a\sim\IG(1/2,1/A^2)$ \citep{makalic2016simple}, which gives Gibbs updates $s^2\mid\cdot\sim\IG\{(n_s+1)/2,\,1/a+S/2\}$ and $a\mid\cdot\sim\IG(1,\,1/A^2+1/s^2)$, where $n_s$ values $v$ with centre $c$ enter through $S=\sum(v-c)^2$.

\paragraph{Hierarchical model.} With $T_i=\sum_k x_{ik}^2$ and $Z_i=\sum_k x_{ik}e_{ik}$ computed from the relevant design column $x$ and partial residual $e$, $\beta_i\mid\cdot\sim\N\big(V_i(Z_i/\sigma^2+\tilde\beta/\sigma^2_\beta),\,V_i\big)$ with $V_i^{-1}=T_i/\sigma^2+1/\sigma^2_\beta$, and $\tilde\beta\mid\cdot\sim\N(\bar\beta,\sigma^2_\beta/N)$, where $\bar\beta$ is the mean of the $\beta_i$; likewise for $\bm\mu$.

\paragraph{Clustering moves.} Each iteration makes $N$ moves. Each move picks a patient $i$ uniformly. Write $L_i(v)\propto\exp\{(vZ_i-v^2T_i/2)/\sigma^2\}$ for patient $i$'s likelihood as a function of its value, $g$ for the $\N(m,\tau^2)$ density, $q(\cdot\mid b)$ for the $\N(b,s_q^2)$ proposal of a new home value ($s_q=1$), $C_i$ for the cluster of a home $i$ (the home and its guests, $n_i$ patients) and $K$ for the number of homes before the move.
\begin{itemize}
\item If $i$ is a home, with or without guests, then with probability $1/2$ each:
\begin{itemize}
\item \emph{cluster move}: if $K>1$, pick another home $j$ uniformly; all members of $C_i$ become guests of $j$, and $b_i$ is removed;
\item \emph{split}: if $i$ has $G\ge2$ guests, pick a subset $S$ of them with $|S|\ge2$ uniformly among the $2^G-G-1$ such subsets, a new home $h\in S$ uniformly, and $u\sim q(\cdot\mid b_i)$; the patients in $S$ form a new cluster with home $h$ and value $b_h=u$.
\end{itemize}
\item If $i$ is a guest of $h$, then with probability $1/2$ each:
\begin{itemize}
\item \emph{return home}: draw $u\sim q(\cdot\mid b_h)$ and propose $\zeta_i=i$, $b_i=u$;
\item \emph{switch}: pick another home $k\neq h$ uniformly and propose $\zeta_i=k$.
\end{itemize}
\end{itemize}
A move that is not possible (a cluster move or a switch with $K=1$, a split from a home with fewer than two guests) leaves the state unchanged. The acceptance probabilities are $\min(1,R)$ with
\begin{align}
R_{\text{cluster}} &= r\prod_{l\in C_i}\frac{L_l(b_j)}{L_l(b_i)}\;\frac{(K-1)\,q(b_i\mid b_j)}{g(b_i)}\times\begin{cases}1, & n_i=1,\\[2pt] \dfrac{1}{(2^G-G-1)\,n_i}, & n_i\ge2,\end{cases} \label{eq:cluster}\\
R_{\text{split}} &= \frac1r\prod_{l\in S}\frac{L_l(u)}{L_l(b_i)}\;\frac{(2^G-G-1)\,|S|\,g(u)}{K\,q(u\mid b_i)}, \label{eq:split}\\
R_{\text{return}} &= \frac{L_i(u)}{L_i(b_h)}\;\frac{1}{r}\;\frac{g(u)}{K\,q(u\mid b_h)}, \label{eq:return}\\
R_{\text{switch}} &= \frac{L_i(b_k)}{L_i(b_h)}, \label{eq:switch}
\end{align}
where in~\eqref{eq:cluster} $G=n_j+n_i-1$ is the number of guests of $j$ after the move, and in~\eqref{eq:split} $G$ is the number of guests of $i$ before it. The moves form reverse pairs: a cluster move of a home without guests is undone by a return home, a cluster move of a home with guests by a split, and a switch by a switch; each ratio is the reciprocal of the ratio of its reverse move, and Section~\ref{app:db} of the Supplementary Material derives them from detailed balance. With $p_c=1$ ($r=\infty$) every proposed cluster move is accepted and every split and return home is rejected, so the chain reaches and keeps $K=1$. With $p_c=0$ ($r=0$) no cluster move is accepted, so a chain started with every patient a home keeps $K=N$. After the $N$ moves, each home value is drawn exactly from its conditional distribution given its members, $b_h\mid\cdot\sim\N\big(V_h(\sum_{l\in C_h}Z_l/\sigma^2+m/\tau^2),V_h\big)$ with $V_h^{-1}=\sum_{l\in C_h}T_l/\sigma^2+1/\tau^2$. Then $m\mid\cdot\sim\N(\bar b,\tau^2/K)$, where $\bar b$ is the mean of the home values, and $\tau$ is updated as above.

\paragraph{AR(1) coefficient.} $\rho$ is updated by a random walk on $\operatorname{atanh}\rho$ (standard deviation $0.05$), including the Jacobian $1-\rho^2$ of the transformation.

\paragraph{Summaries of the partition.} Because cluster labels are not identified, we summarize clustering by the posterior co-clustering matrix, whose $(i,j)$ element is the posterior probability that patients $i$ and $j$ are in the same cluster, by the posterior distribution of $K$, and by the partition that minimizes the posterior expected variation of information \citep{meila2007comparing,wade2018bayesian} among the sampled partitions.

\paragraph{Verification and software.} We checked the samplers in three ways (Section~\ref{app:verify} of the Supplementary Material). (i) For $N=4$ patients, where all 15 partitions can be enumerated, the posterior partition probabilities from the sampler (with $m$ and $\tau$ estimated) agree with the exact values to within $0.0014$ ($p_c=0.3$) and $0.0015$ ($p_c=0.9$); for $N$ up to 6 (203 partitions) and $p_c$ up to $0.99$ the total variation distance is at most $0.014$. For every state with $N=4$ and $N=5$, the probabilities with which the code proposes each move and its reverse, estimated from $10^6$ proposals per state, agree with the proposal probabilities in~\eqref{eq:cluster}--\eqref{eq:switch}. A sampler with the cluster move but without the split converges to a different distribution (total variation $0.11$ to $0.53$). (ii) The collapsed spike-and-slab update gives an inclusion probability of $0.323$ against an exact value of $0.322$, and the half-Cauchy and AR(1) components reproduce exact quantiles and the multivariate normal likelihood. (iii) Independent implementations in R and in C++ (through Rcpp) draw random numbers in the same order and produce identical chains (maximum absolute difference $0$) for all models, with and without AR(1) errors, including the clustering model with $p_c=0$ and $p_c=1$. With \val{run.iter} iterations and AR(1) errors, the median time for one fit of the clustering model was \val{time.c.small} seconds for $N=10$ patients and $B=5$ blocks and \val{time.c.large} seconds for $N=20$ and $B=10$ (\val{time.h.small} and \val{time.h.large} seconds for the hierarchical model) on one core of the cluster used for the simulations. Both models are implemented in the R package \textsf{BayesClustNof1} \citep{bayesclustnof1}, which contains the code used for all results in this article; a user guide that reproduces the analysis of Section~\ref{sec:app} is provided as supplementary material.

\section{Simulation study 1: clustered effects of different spread}
\label{sec:sim1}

We report both simulation studies following the guidance of \citet{morris2019using}.

\subsection{Design}
\paragraph{Aim.} To compare the accuracy and calibration of the hierarchical and clustering models when some patients share exactly the same treatment effect, for effects of small, moderate and large spread, and to see whether the nuisance effects matter.

\paragraph{Data-generating mechanism.} Data were generated from model~\eqref{eq:outcome} for $N\in\{10,20\}$ patients and $B\in\{5,10\}$ blocks. Each block has two treatment periods of six days ($t_{ik}=0,\dots,5$), one on treatment and one on control in random order, giving $12B$ observations per patient. Baselines are $\bm\mu=(-15,8,-5,15,8,-5,12,-15,3,-15)$ (repeated for $N=20$) and errors are independent with $\sigma^2=1$. The base set of true treatment effects is
\[
\bm\beta^{(1)}=(0.10,1.50,0.75,-1.00,1.50,0.75,2.00,0.30,-1.00,0.10),
\]
which has six distinct values (four tied pairs and two singletons; for $N=20$ the vector is repeated, so every value is shared by at least two patients). We also used a compressed set, $\bm\beta^{(2)}=0.3\,\bm\beta^{(1)}$, and a spread-out set, $\bm\beta^{(3)}=2\,\bm\beta^{(1)}$. Each set is crossed with the eight combinations of $\alpha\in\{0,0.2\}$, $\delta\in\{0,0.3\}$ and $\bm\gamma\in\{\bm0,\bm\gamma^{*}\}$, where $\bm\gamma^{*}=(-0.5,-0.25,0.25,0.5)$ for $B=5$ and $(-0.5,-0.25,0.25,0.5,0,-0.5,-0.25,0.25,0.5)$ for $B=10$, giving 24 scenarios for each of the four designs.

\paragraph{Methods.} The hierarchical model and the clustering model with $p_c=0.3$, both with independent errors, were fitted to every dataset with \val{run.iter} iterations, of which the first half was discarded. We ran $S=\val{run.S}$ replications of each scenario and design, \val{n.s1} datasets in all; replication $s$ of scenario $k$ used the random seed $2025+1000k+s$.

\paragraph{Estimands and performance measures.} The estimands are the patient-specific effects $\beta_i$. For each dataset we computed the root mean squared error over patients of the posterior means, $\{N^{-1}\sum_i(\hat\beta_i-\beta_i)^2\}^{1/2}$, and the proportion of patients whose equal-tailed 95\% credible interval contained $\beta_i$, together with the mean width of the intervals; we report the averages over replications as RMSE, coverage and width. Because every model is fitted to the same datasets, models are compared through the paired differences of the per-dataset RMSE, and a difference is called significant when its 95\% confidence interval excludes zero. The Monte Carlo standard error of a mean paired RMSE difference between the clustering and hierarchical models was at most \val{mcse.rmse}, and that of a coverage at most \val{mcse.cov}, in every scenario of both simulation studies.

\subsection{Results}
Table~\ref{tab:sim1design} summarizes the results by set of true effects and design. The nuisance effects made little difference: within a set of effects and a design, the RMSE of each model varied by less than $\val{s1.nuis.range}$, the coverage by at most $\val{s1.nuis.cov}$ and the relative gain of the clustering model by at most \val{s1.nuis.gain} percentage points across the eight nuisance scenarios, so the table averages over them.

\emph{Accuracy.} With the base effects, the clustering model reduced the RMSE of $\bm\beta$ by \val{s1.red.b1.10.5}\% and \val{s1.red.b1.10.10}\% for $N=10$ ($B=5$ and $10$) and by \val{s1.red.b1.20.5}\% and \val{s1.red.b1.20.10}\% for $N=20$. With the spread-out effects the reductions were larger, \val{s1.red.b3.min}\% to \val{s1.red.b3.max}\%. The gain grows with $N$ because, with 20 patients, every true value is shared by at least two patients, so that exact pooling within clusters has more to work with. With the compressed effects (values between $-0.3$ and $0.6$) the two models were about equally accurate (differences between \val{s1.pct.b2.min} and \val{s1.pct.b2.max} of the hierarchical RMSE). Over the \val{s1.nscen} combinations of scenario and design, the clustering model had a significantly lower RMSE in \val{s1.better} and a significantly higher RMSE in \val{s1.worse}, all with the compressed effects and $B=5$; the largest increase was \val{s1.maxinc}.

\emph{Uncertainty.} The clustering model's intervals were \val{s1.narrow.min}\% to \val{s1.narrow.max}\% narrower than those of the hierarchical model. Its coverage was close to nominal for the base and spread-out effects (\val{s1.cov.c.b13.min} to \val{s1.cov.c.b13.max}; hierarchical model \val{s1.cov.h.b13.min} to \val{s1.cov.h.b13.max}) but too low for the compressed effects (\val{s1.cov.c.b2.min} to \val{s1.cov.c.b2.max}, against \val{s1.cov.h.b2.min} to \val{s1.cov.h.b2.max}). The shortfall was concentrated in the patients with the most extreme effects, $\beta_i=\val{s1.pp.ext.lo}$ and $\val{s1.pp.ext.hi}$, which the clustering model merges with their neighbours: for these patients its coverage was \val{s1.pp.c.ext.min} to \val{s1.pp.c.ext.max} across designs (hierarchical model \val{s1.pp.h.ext.min} to \val{s1.pp.h.ext.max}), whereas for all other patients it was at least \val{s1.pp.c.mid.min}.

\input{tables/sim1_by_design.tex}

\section{Simulation study 2: patterns of heterogeneity, autocorrelation and the choice of prior}
\label{sec:sim2}

\subsection{Design}
\paragraph{Aims.} The first study contains only exact ties. The second study asks (i) for which patterns of heterogeneity local borrowing helps, (ii) how sensitive the clustering model is to $p_c$, and (iii) what happens when the errors are autocorrelated.

\paragraph{Data-generating mechanisms.} With the same designs as above ($N\in\{10,20\}$, $B\in\{5,10\}$, six days per period, $\bm\mu$ and $\sigma^2$ as before), we generated five patterns of true effects: \emph{tied} ($\bm\beta^{(1)}$); \emph{continuous}, $\beta_i\sim\N(0.3,0.5^2)$ independently (no true clusters); \emph{near-ties}, three centres $-0.5,0.5,1.5$ assigned in turn plus $\N(0,0.1^2)$ jitter; \emph{rare responders}, $\beta_i=0$ except for two of every ten patients ($\beta_3=\beta_7=1.5$, and also $\beta_{13}=\beta_{17}=1.5$ when $N=20$); and \emph{null}, all $\beta_i=0$. Random effects were redrawn in each replication. Errors were independent, or AR(1) within periods with $\rho=0.4$\ifARstationary, each period starting from the stationary distribution\fi, and the nuisance effects were either all non-zero ($\alpha=0.2$, $\delta=0.3$, $\bm\gamma=\bm\gamma^{*}$) or all zero. This gives $5\times2\times2=20$ cells per design and 80 in all.

\paragraph{Methods.} In every replication \val{n.models} models were fitted to the same dataset: the hierarchical model (H); the clustering model with $p_c=0.1,0.3,0.5$ and $0.9$ (C denotes $p_c=0.3$) and with $p_c=1$ (complete pooling);\ifNP\ the no-pooling reference (NP);\fi\ifCIND\ the hierarchical model assuming independent errors (H-ind); and the clustering model with $p_c=0.3$ assuming independent errors (C-ind). All models except H-ind and C-ind include AR(1) errors. For H, H-ind, C and C-ind we also recorded the estimates of the nuisance effects, the baselines $\bm\mu$, $\sigma^2$ and $\rho$.\else\ and the hierarchical model assuming independent errors (H-ind). All models except H-ind include AR(1) errors.\fi{} We ran $S=\val{run.S}$ replications per cell (\val{n.s2} datasets, \val{n.s2fits} model fits) with \val{run.iter} iterations, of which the first half was discarded. Replication $s$ of cell $k$ used seed $3025+1000k+s$ for the data and $7025+1000k+s$ for the random effects.

\paragraph{Performance measures.} As in the first study. In addition we recorded the effective sample size (ESS, by batch means) of every fit. A separate convergence study ran four chains with different random seeds, from the same initial values, for H and the clustering model ($p_c=0.3$ and $0.9$) on five datasets of each pattern for each design (\val{conv.ndata} datasets, independent errors and non-zero nuisance effects), and computed the split $\hat R$ statistic \citep{gelman2013bayesian} and the ESS. We report how often $\hat R$ exceeded $1.01$, the conservative threshold suggested by \citet{vehtari2021rank}, in addition to its largest value.

\subsection{Results}
Table~\ref{tab:sim2} shows the main comparison for independent data with non-zero nuisance effects; Table~\ref{tab:pc} summarizes all 80 cells by pattern and value of $p_c$.

\begin{figure}[tbp]\centering
\includegraphics[width=\linewidth]{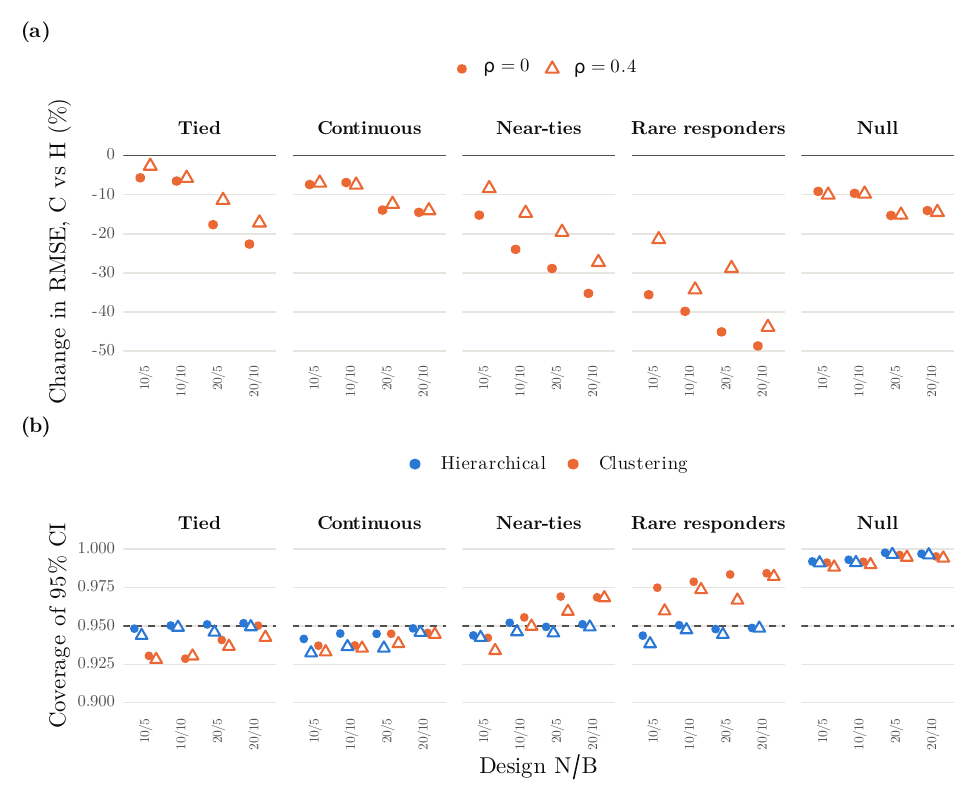}
\caption{Simulation study 2, all 80 cells (both models with AR(1) errors). Each point pools the cells with zero and with non-zero nuisance effects (2\,000 datasets), whose results differed by at most \val{fig.s2.nuisdiff} percentage points in (a) and \val{fig.s2.covdiff} in (b). (a) Change in RMSE of the clustering model ($p_c=0.3$) relative to the hierarchical model, $100\times(\mathrm{RMSE}_{\mathrm C}-\mathrm{RMSE}_{\mathrm H})/\mathrm{RMSE}_{\mathrm H}$, with 95\% confidence intervals from the paired differences (most are smaller than the symbols); negative values favour the clustering model. (b) Coverage of the 95\% credible intervals of $\bm\beta$; circles $\rho=0$, triangles $\rho=0.4$; dashed line: nominal level. Design: number of patients $N$ and of blocks $B$.}
\label{fig:sim2}
\end{figure}

\emph{Clustering versus hierarchical.} With $p_c=0.3$, the clustering model had a significantly lower RMSE than the hierarchical model in \val{s2.better.pc03.of80} cells and a significantly higher RMSE in \val{s2.worse.pc03.w}. The gain depended on the pattern. In Table~\ref{tab:sim2} it was \val{s2.red.rare.min}\% to \val{s2.red.rare.max}\% for rare responders, \val{s2.red.near.min}\% to \val{s2.red.near.max}\% for near-ties, \val{s2.red.tied.min}\% to \val{s2.red.tied.max}\% for tied effects, \val{s2.red.cont.min}\% to \val{s2.red.cont.max}\% for continuous effects and \val{s2.red.null.min}\% to \val{s2.red.null.max}\% for null effects. The explanation for the rare responders is that a single between-patient variance cannot describe two responders among eight non-responders: it is too large for the non-responders, which are then pooled too little, and too small for the responders, which are pulled toward zero. Coverage of the clustering model ranged from \val{s2.cov.pc03.min} to \val{s2.cov.pc03.max} over the 80 cells (hierarchical model \val{s2.cov.h.min} to \val{s2.cov.h.max}) and was lowest for \val{s2.cov.pc03.minwhere}. Figure~\ref{fig:sim2} shows the change in RMSE and the coverage in every cell; the upper limit of the 95\% confidence interval for the change in RMSE was below zero in all \val{fig.s2.ncell} cells (at most $\val{fig.s2.ci.max}\%$). The posterior mean number of clusters of the clustering model stayed close to its prior mean in every pattern (Table~\ref{tab:sim2}; \val{K.c.10.min} to \val{K.c.10.max} for $N=10$ and \val{K.c.20.min} to \val{K.c.20.max} for $N=20$, against prior means of \val{prior.K10} and \val{prior.K20}), although the true number of distinct effects ranged from one to $N$; it rose by \val{fac.K.N.min} to \val{fac.K.N.max} when the number of patients doubled, whereas the number of blocks and the autocorrelation changed it by at most \val{fac.K.Brho}. With a few weeks of data per patient the partition is only weakly identified, and the gains of the clustering model come from pooling patients with similar effects within each posterior draw rather than from recovering the number of clusters. The design mattered in different ways for the three analyses (Table~\ref{tab:sim2}). Doubling the number of blocks reduced the RMSE of every model by \val{dB.min}\% to \val{dB.max}\%, close to the 29\% expected when the amount of data per patient doubles. Doubling the number of patients had little effect without pooling (at most \val{dN.np.max}\%) or in the hierarchical model (at most \val{dN.h.max}\%, except with null effects, where the hierarchical model pools all patients and its RMSE fell by \val{dN.h.null.min}\% to \val{dN.h.null.max}\%), because each patient's effect is estimated mainly from that patient's own data. It reduced the RMSE of the clustering model by \val{dN.c.min}\% to \val{dN.c.max}\% in the four patterns with heterogeneity (\val{dN.c.null.min}\% to \val{dN.c.null.max}\% with null effects): with more patients, each patient is more likely to have others with similar effects to share a cluster with. The advantage of the clustering model therefore grew with the number of patients in every pattern, by \val{fac.gainN.min} to \val{fac.gainN.max} percentage points of relative RMSE across matched cells. More blocks increased it as well when the effects were clustered (by \val{fac.gainB.nr.min} to \val{fac.gainB.clu.max} percentage points with near-ties and rare responders), but changed it by at most \val{fac.gainB.unc} points with continuous or null effects.

\emph{Factors that made little difference.} Whether the nuisance effects were zero or non-zero hardly mattered: across matched cells it changed the coverage of either model by at most $\val{fac.nuis.cov}$, the relative gain of the clustering model by at most \val{fac.nuis.gain} percentage points, its number of clusters by at most \val{fac.nuis.K} and the false-positive rates of Table~\ref{tab:detect} by at most \val{fac.nuis.fpr} percentage point, so Tables~\ref{tab:pc}, \ref{tab:ar1} and \ref{tab:detect} average over the two settings. The coverage of the hierarchical model was equally insensitive to the design and to autocorrelation in the data (changes of at most $\val{fac.cov.h}$ when $N$, $B$ or $\rho$ changed), whereas that of the clustering model rose with the number of patients, by up to $\val{fac.cov.cN.max}$.

\begin{figure}[tbp]\centering
\includegraphics[width=\linewidth]{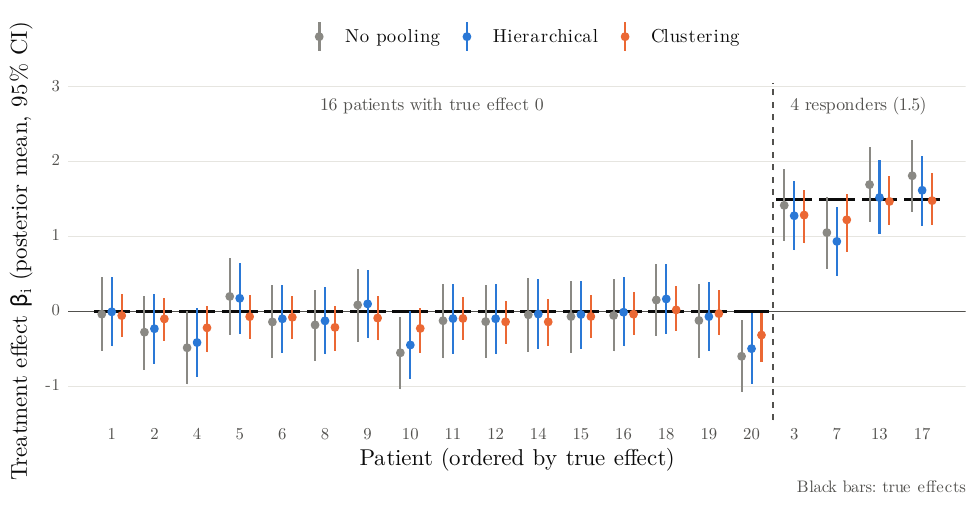}
\caption{One simulated dataset (rare responders; $N=20$, $B=5$, $\rho=0$, non-zero nuisance effects; replication~1 of Simulation study~2). Posterior means and 95\% credible intervals of the patient effects $\beta_i$ under no pooling, the hierarchical model and the clustering model ($p_c=0.3$), all with AR(1) errors. Black bars: true effects.}
\label{fig:example}
\end{figure}

\begin{figure}[tbp]\centering
\includegraphics[width=\linewidth]{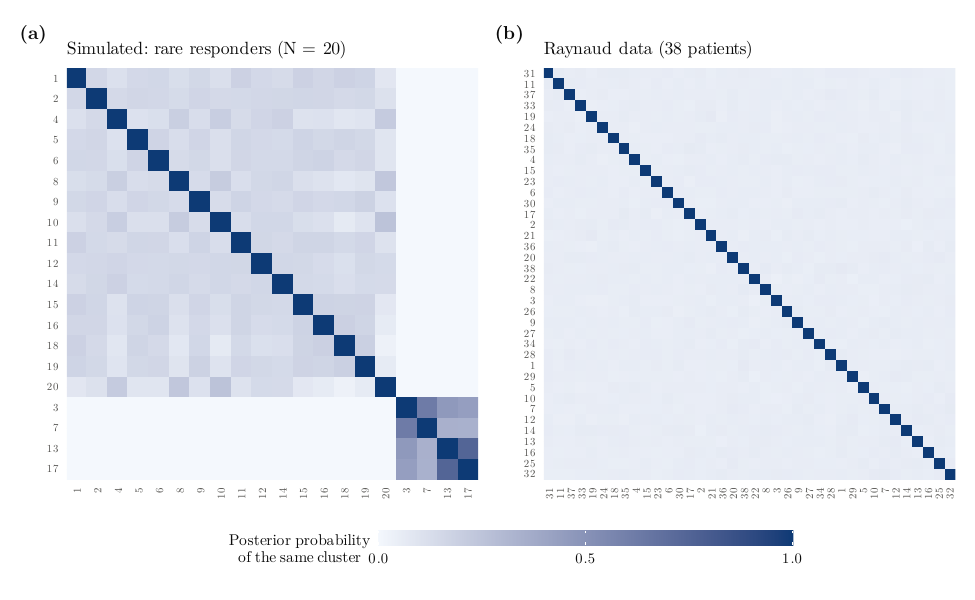}
\caption{Posterior probability that two patients share a cluster of $\bm\beta$ under the clustering model ($p_c=0.3$, AR(1) errors). (a) The simulated dataset of Figure~\ref{fig:example}, patients ordered as there; (b) the Raynaud data, patients ordered by their no-pooling estimate.}
\label{fig:similarity}
\end{figure}

\emph{An example.} Figure~\ref{fig:example} shows one dataset: the first replication of the rare-responder cell with $N=20$, $B=5$, $\rho=0$ and non-zero nuisance effects. Without pooling, the estimates of the four responders ranged from \val{ex.resp.lo.np} to \val{ex.resp.hi.np}. The hierarchical model shrank every estimate toward the overall mean by about the same factor. This reduced the error for the non-responders (RMSE \val{ex.rmse.non.h} against \val{ex.rmse.non.np} without pooling) but pulled the responders down, to between \val{ex.resp.lo.h} and \val{ex.resp.hi.h} (RMSE \val{ex.rmse.resp.h} against \val{ex.rmse.resp.np}). The clustering model kept the two groups apart and pooled within each: the responders' estimates lay between \val{ex.resp.lo.c} and \val{ex.resp.hi.c}, the RMSE was \val{ex.rmse.non.c} for the non-responders and \val{ex.rmse.resp.c} for the responders (\val{ex.rmse.c} overall, against \val{ex.rmse.h} for the hierarchical model and \val{ex.rmse.np} without pooling), and the average width of the 95\% intervals was \val{ex.width.c}, against \val{ex.width.h}. The posterior similarity matrix of the clustering model (Figure~\ref{fig:similarity}(a)) shows the partition behind these estimates: the posterior probability that two responders shared a cluster was \val{ex.sim.resp} on average, and the probability that a responder shared a cluster with a non-responder was \val{ex.sim.cross}.

\ifNP
\emph{No pooling.} The reference with the between-patient variances fixed at 25 had a significantly higher RMSE than the hierarchical model in \val{np.worse.of80} cells: \val{np.inc.het.min}\% to \val{np.inc.het.max}\% higher for the four patterns with heterogeneity and \val{np.inc.null.min}\% to \val{np.inc.null.max}\% higher for null effects (average RMSE over all cells $\val{np.rmse.all}$ against $\val{s2.rmse.all.h}$ for H and $\val{s2.rmse.all.pc03}$ for C), with coverage \val{np.cov.min} to \val{np.cov.max}. A hierarchical comparator with a large fixed variance therefore understates what global borrowing can achieve and overstates the advantage of any clustering model.
\fi

\emph{Sensitivity to $p_c$.} Increasing $p_c$ lowered the RMSE for rare responders and near-ties and raised it for tied and continuous effects (Table~\ref{tab:pc}). Averaged over all cells, the RMSE was $\val{s2.rmse.all.pc01}$, $\val{s2.rmse.all.pc03}$, $\val{s2.rmse.all.pc05}$ and $\val{s2.rmse.all.pc09}$ for $p_c=0.1,0.3,0.5$ and $0.9$, against $\val{s2.rmse.all.h}$ for the hierarchical model. Calibration moved the other way: the lowest coverage in any cell was $\val{s2.cov.pc01.min}$, $\val{s2.cov.pc03.min}$, $\val{s2.cov.pc05.min}$ and $\val{s2.cov.pc09.min}$. With $p_c=0.1$, $0.3$ or $0.5$ the clustering model was significantly better than the hierarchical model in all 80 cells; with $p_c=0.9$ it was significantly worse in \val{s2.worse.pc09} cells\val{s2.worse.pc09.desc}. With tied effects it presumably merges groups whose true effects differ by only $0.2$ to $0.5$. The results by design (Table~\ref{tab:pc_design} of the Supplementary Material) show that the effect of $p_c$ depends on the number of patients: with tied effects and $N=10$, $p_c=0.9$ was less accurate than the hierarchical model (RMSE \val{pcd.tied10.pc09} against \val{pcd.tied10.h}), whereas with $N=20$ it was more accurate than the hierarchical model for every pattern and design. For rare responders $p_c=0.9$ was the best value in every design, and for tied, continuous and null effects $p_c=0.3$ was within \val{pcd.pc03.gap} of the best value of $p_c$ in every design. At the end of the range, $p_c=1$ put all patients in a single cluster in every fit and estimated one common effect: its RMSE was between \val{pc1.rmse.het.min} and \val{pc1.rmse.het.max} in the \val{pc1.nhet} cells with heterogeneous effects, where it was significantly worse than the hierarchical model in \val{pc1.worse.het}, and \val{pc1.rmse.null} on average with null effects (Table~\ref{tab:pc}). Its intervals were very wide (coverage $1$ in every cell), because the single cluster also forces one baseline on all patients, so that the differences between patients' baselines enter the error variance. The clustering model with $0<p_c<1$ thus lies between the hierarchical model and complete pooling, and the values of $p_c$ that we studied keep it much closer to the former.

\emph{Autocorrelated errors.} With $\rho=0.4$ in the data (Table~\ref{tab:ar1}), the models with AR(1) errors estimated $\rho$ well (average posterior mean \val{ar.rho.min} to \val{ar.rho.max} across the \val{ar.ncell} cells) and kept coverage close to nominal (\val{ar.cov.h.min} to \val{ar.cov.h.max} for the hierarchical model and \val{ar.cov.c.min} to \val{ar.cov.c.max} for the clustering model). The hierarchical model that assumed independent errors had intervals \val{ar.narrow.min}\% to \val{ar.narrow.max}\% narrower and a coverage of only \val{ar.hind.cov.min} to \val{ar.hind.cov.max} in the four patterns with heterogeneity; it was also significantly less accurate than the hierarchical model with AR(1) errors in \val{ar.hind.worse} of the \val{ar.ncell} cells. When the data were independent, fitting AR(1) errors changed the RMSE of the hierarchical model by at most \val{ar.cost.max}. The clustering model remained significantly more accurate than the hierarchical model in all \val{ar.c.better} cells with autocorrelated data.\ifCIND{} The clustering model was affected in the same way when it ignored the autocorrelation (C-ind; Table~\ref{tab:ar1}, and Figure~\ref{fig:ar1} of the Supplementary Material): its intervals were \val{ar.cnarrow.min}\% to \val{ar.cnarrow.max}\% narrower than those of C, its coverage was \val{ar.cind.cov.min} to \val{ar.cind.cov.max} in the four patterns with heterogeneity, and it was significantly less accurate than C in \val{ar.cind.worse} of the \val{ar.ncell} cells and more accurate in \val{ar.cind.better}. Its posterior mean number of clusters was almost unchanged (\val{ar.K.cind.10} and \val{ar.K.cind.20} for $N=10$ and $N=20$, against \val{ar.K.c.10} and \val{ar.K.c.20} for C): ignoring the autocorrelation made its intervals too narrow but did not make it split the patients into more clusters. When the data were independent, fitting AR(1) errors changed the RMSE of the clustering model by at most \val{ar.ccost.max}. On independent data the two versions of each model were practically identical (left half of Table~\ref{tab:ar1}): their coverage differed by at most \val{ar.rho0.covdiff} and their interval width by at most \val{ar.rho0.widthdiff}\%. By design (Table~\ref{tab:ar1_design} of the Supplementary Material), the damage from ignoring the autocorrelation did not shrink with more data: in every design the models that ignored it covered only \val{ard.cov.min} to \val{ard.cov.max} of the effects in the patterns with heterogeneity, with intervals \val{ard.narrow.min}\% to \val{ard.narrow.max}\% too narrow. For the clustering model the loss of accuracy grew with the number of patients, from \val{ard.costC.10.min}\% to \val{ard.costC.10.max}\% with $N=10$ to \val{ard.costC.20.min}\% to \val{ard.costC.20.max}\% with $N=20$. With both models ignoring the autocorrelation, the clustering model was significantly more accurate than the hierarchical model \val{ar.cind.vs.hind.desc}.\fi

\emph{Detecting responders.} The posterior probability of benefit can be used to declare individual patients responders; we declared patient~$i$ a responder when $P(\beta_i>0\mid\mathbf y)>0.95$ (Table~\ref{tab:detect}). With rare responders, every model with AR(1) errors declared almost all true responders (sensitivity at least \val{det.sens.min} in every cell). The models differed in how often a patient with no effect was declared a responder. Across the rare-responder cells this false-positive rate was \val{det.fpr.rare.c.min} to \val{det.fpr.rare.c.max} for the clustering model, against \val{det.fpr.rare.h.min} to \val{det.fpr.rare.h.max} for the hierarchical model and \val{det.fpr.rare.np.min} to \val{det.fpr.rare.np.max} without pooling. The hierarchical model declared false responders slightly more often than no pooling did, in every one of these cells, because it pulls the patients with no effect toward the responders. When no patient responded, both models declared few responders (\val{det.fpr.null.h.min} to \val{det.fpr.null.h.max} for the hierarchical and \val{det.fpr.null.c.min} to \val{det.fpr.null.c.max} for the clustering model, against \val{det.fpr.null.np.min} to \val{det.fpr.null.np.max} without pooling). The false-positive rate of the clustering model also fell as the series grew, from \val{fac.fpr.c.r0.small} with $N=10$, $B=5$ to \val{fac.fpr.c.r0.large} with $N=20$, $B=10$ (from \val{fac.fpr.c.r4.small} to \val{fac.fpr.c.r4.large} with $\rho=0.4$), whereas that of the hierarchical model stayed between \val{fac.fpr.h.min} and \val{fac.fpr.h.max} in every design. Ignoring autocorrelation inflated the false-positive rate of the hierarchical model: with $\rho=0.4$ it was \val{det.fpr.rare.hind.min} to \val{det.fpr.rare.hind.max} with rare responders and \val{det.fpr.null.hind.min} to \val{det.fpr.null.hind.max} with null effects.\ifCIND{} For the clustering model that ignored the autocorrelation (C-ind) it was \val{det.fpr.rare.cind.min} to \val{det.fpr.rare.cind.max} and \val{det.fpr.null.cind.min} to \val{det.fpr.null.cind.max}, respectively.\fi

\ifCIND\emph{Nuisance parameters.} Section~\ref{app:nuis} of the Supplementary Material reports how well the models estimated the time, period and block effects, the baselines and the error variance. With independent data (Table~\ref{tab:nuis} of the Supplementary Material), the hierarchical and clustering models estimated the effects common to all patients equally well (RMSE within \val{nu.hc.maxdiff}\% of each other), and the RMSE decreased when either the number of patients or the number of blocks increased; for the period effect, for example, from \val{nu.rmse.delta.h.small} with $N=10$, $B=5$ to \val{nu.rmse.delta.h.large} with $N=20$, $B=10$ in the hierarchical model. The time trend and $\sigma^2$ were covered at close to the nominal rate (\val{nu.cov.alpha.min} to \val{nu.cov.alpha.max} and \val{nu.cov.sigma2.min} to \val{nu.cov.sigma2.max}), the period effect at \val{nu.cov.delta.min} to \val{nu.cov.delta.max} and the block effects at only \val{nu.cov.gamma.min} to \val{nu.cov.gamma.max}. This is a property of the spike-and-slab priors: a small non-zero effect is excluded in some datasets, and its interval then collapses to zero and misses the true value. Coverage followed the posterior inclusion probability: with $N=10$ and $B=5$ the period effect was included with probability \val{nu.inc.delta.small} and covered in \val{nu.cov.delta.small} of the datasets, and with $N=20$ and $B=10$ it was included with probability \val{nu.inc.delta.large} and covered in \val{nu.cov.delta.large}; the block effects, of size $0.25$ and $0.5$, were included with probability \val{nu.inc.gamma.min} to \val{nu.inc.gamma.max} in every design. Zero nuisance effects were included with probability at most \val{nu.inc.z.max}. Because the baselines absorb block effects that are shrunk toward zero, they too were covered less often (\val{nu.cov.mu.min} to \val{nu.cov.mu.max}), most of all with $B=10$; the clustering model estimated them more accurately than the hierarchical model (RMSE \val{nu.rmse.mu.c.min} to \val{nu.rmse.mu.c.max} against \val{nu.rmse.mu.h.min} to \val{nu.rmse.mu.h.max}), because the true baselines contain ties. None of this carries over to the treatment effects, which are estimated from contrasts within blocks and whose coverage was close to nominal (Table~\ref{tab:sim2}). With autocorrelated data (Table~\ref{tab:nuis_ar} of the Supplementary Material), each model that ignored the autocorrelation covered every nuisance parameter less often than the same model with AR(1) errors (for the hierarchical model, the time trend \val{nu.ar.cov.alpha.hind} against \val{nu.ar.cov.alpha.h} and the block effects \val{nu.ar.cov.gamma.hind} against \val{nu.ar.cov.gamma.h}), and its posterior mean of $\sigma^2$ (\val{nu.s2.ind.min} to \val{nu.s2.ind.max}) was close to the marginal variance $1/(1-\rho^2)=1.19$ rather than to the innovation variance 1 (models with AR(1) errors: \val{nu.s2.ar.min} to \val{nu.s2.ar.max}).

\fi\emph{Convergence.} Table~\ref{tab:conv} reports the multiple-chain study. For the hierarchical model and the clustering model with $p_c=0.3$, the worst split $\hat R$ over the \val{conv.ndata} datasets was \val{conv.rhat.beta} for the $\beta_i$, \val{conv.rhat.scale} for the between-patient scale and \val{conv.rhat.K} for the number of clusters, and the smallest effective sample size over the four chains was \val{conv.ess.min} for the $\beta_i$. In the single-chain fits of the main study, 95\% of the fits of the clustering model with $p_c=0.3$ had an effective sample size of at least \val{conv.ess5.c} for every $\beta_i$, out of \val{run.keep} retained draws. The clustering model with $p_c=0.9$ mixed more slowly ($\hat R$ up to \val{conv.rhat.pc09}, for one dataset with \val{conv.pc09.where}), because large clusters are rarely broken up when $p_c$ is high; this is a further reason not to use large values of $p_c$.

\input{tables/sim2_main.tex}

\input{tables/sim2_pc.tex}

\input{tables/sim2_ar1.tex}

\input{tables/sim2_detect.tex}

\ifCIND

\fi

\input{tables/convergence.tex}

\section{Application: sildenafil for Raynaud phenomenon}
\label{sec:app}

\citet{roustit2018demand} conducted a series of N-of-1 trials of on-demand sildenafil in patients with Raynaud phenomenon, and made the data publicly available \citep{roustit2018data}. Each patient completed two to five blocks; each block contained three one-week periods (placebo, sildenafil 40\,mg and sildenafil 80\,mg) in random order, and the Raynaud Condition Score (RCS, from 0 to 10; lower values indicate fewer symptoms) was recorded daily. We compare placebo with 40\,mg using the 1{,}537 daily observations of the 38 patients ($769$ on placebo and $768$ on sildenafil), with $t_{ik}$ the day of the week and $P_{ik}$ the position of the week among the two retained weeks of its block. We fitted the hierarchical model, the clustering model with $p_c=0.3$, the no-pooling reference and complete pooling (the clustering model with $p_c=1$), each with independent and with AR(1) errors (20{,}000 iterations, first half discarded).

Table~\ref{tab:app} reports the main results; $\beta_i<0$ favours sildenafil. All models that pool estimated a small average effect, $\bar\beta$ about $-0.08$, with a posterior probability of \val{app.pneg.min} to \val{app.pneg.max} that it is negative. The time effect was excluded (inclusion probability at most \val{app.alpha.incl.max}) and the period effect was probably excluded (\val{app.delta.incl.min} to \val{app.delta.incl.max}), whereas block effects were included: in the hierarchical model the inclusion probabilities of the second and third blocks were \val{app.g2.incl} and \val{app.g3.incl}, with $\gamma_2=\val{app.g2}$ and $\gamma_3=\val{app.g3}$, so symptoms were less severe in the second and third blocks than in the first, under both treatments. The lag-one autocorrelation of the errors was $\rho=\val{app.rho}$ (95\% interval $\val{app.rho.lo}$ to $\val{app.rho.hi}$); allowing for it changed the treatment-effect estimates very little.

\begin{figure}[tbp]\centering
\includegraphics[width=0.96\linewidth]{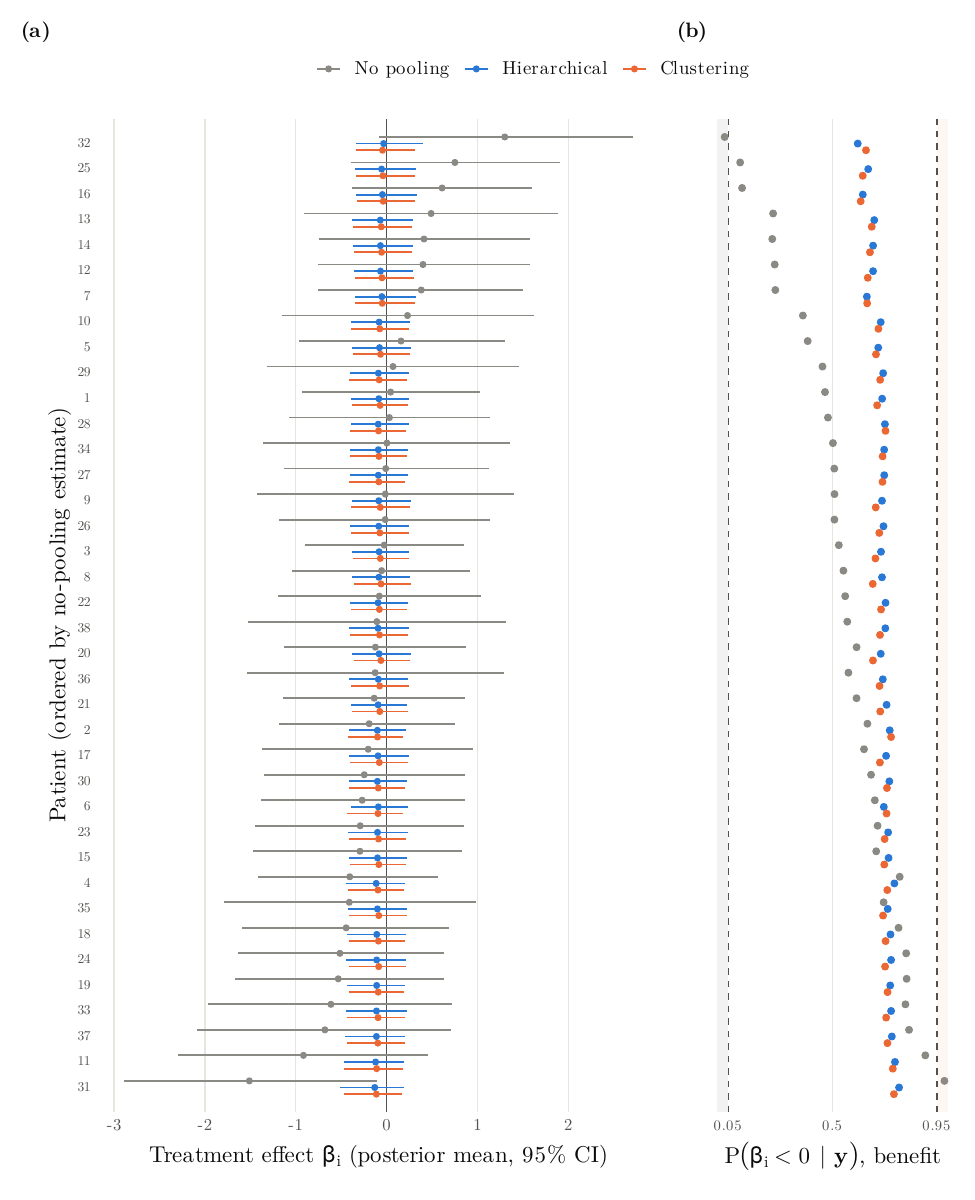}
\caption{Raynaud data: effect $\beta_i$ of sildenafil 40\,mg for the 38 patients under the no-pooling reference, the hierarchical model and the clustering model ($p_c=0.3$), all with AR(1) errors; $\beta_i<0$ favours sildenafil. (a) Posterior means and 95\% credible intervals. (b) Posterior probability of benefit, $P(\beta_i<0\mid\mathbf y)$; dashed lines at $0.05$ and $0.95$ (outside them a patient would be declared to be harmed or to benefit). Patients are ordered by their no-pooling estimate.}
\label{fig:forest}
\end{figure}

The data show very little heterogeneity in the effect of 40\,mg. In the hierarchical model the posterior median of $\sigma_\beta$ was $\val{app.sigb.med}$ (95\% interval $\val{app.sigb.lo}$ to $\val{app.sigb.hi}$), and it stayed between $0.09$ and $0.10$ when the half-Cauchy scale $A_\beta$ was set to $0.5$, $1$, $2$ or $5$. The clustering model reached the same conclusion through its base distribution: the median of $\tau$ for $\bm\beta$ was $\val{app.tau.med}$ ($\val{app.tau.lo}$ to $\val{app.tau.hi}$), so that all home values, whichever cluster they belong to, lie close together. The posterior number of clusters of $\bm\beta$ (median \val{app.K.c.med}, 95\% interval \val{app.K.c.lo} to \val{app.K.c.hi}) matched its prior mean of \val{app.K.prior} for $N=38$ and $p_c=0.3$ (Proposition~\ref{prop:partition}). When the effects are this similar the data carry little information about the partition, and the number of clusters reflects the prior. The posterior similarity matrix shows no group structure (Figure~\ref{fig:similarity}(b)): unlike in the simulated example of panel~(a), the posterior probability that two patients shared a cluster lay between \val{app.sim.min} and \val{app.sim.max} for every pair. The conclusions about the patients did not depend on it: under both models, with or without AR(1) errors, every patient's 95\% interval for $\beta_i$ included zero (Figure~\ref{fig:forest}), and no patient had a posterior probability above $0.95$ of benefit (largest \val{app.maxben}) or of harm (largest \val{app.maxharm}). Figure~\ref{fig:forest}(b) shows these posterior probabilities of benefit, $P(\beta_i<0\mid\mathbf y)$: under the hierarchical and clustering models with AR(1) errors they lay between \val{app.pben.min} and \val{app.pben.max} for every patient, whereas without pooling they ranged from \val{app.pben.np.min} to \val{app.pben.np.max}.

The no-pooling reference behaves very differently (Figure~\ref{fig:forest}). Its intervals are \val{app.np.widthratio} times as wide, and it gives $P(\beta_i<0\mid\mathbf y)>0.95$ for patient~\val{app.np.ben.ids} ($\beta_{31}=$ \val{app.np.b31}) and $P(\beta_i>0\mid\mathbf y)>0.95$ for patients~\val{app.np.harm.ids} (for example $\beta_{32}=$ \val{app.np.b32}). These patients have the most extreme separate estimates. However, the standard deviation of the 38 separate least-squares estimates ($0.49$) equals the root mean square of their standard errors ($0.49$), which is what sampling error alone would produce if all patients had the same effect. The apparent responders and non-responders are therefore what an analysis without pooling is expected to show in the absence of any heterogeneity, and the models that estimate the amount of pooling correctly decline to single them out.

Complete pooling, at the other extreme, gives every patient the same effect, \val{app.cp.beta.ar} with AR(1) errors (Table~\ref{tab:app}). Its estimate of the common effect is close to the average effect of the other models, but because it also forces one baseline on all patients, whose mean scores differ widely, the error variance absorbs the differences between patients ($\sigma^2=\val{app.cp.sigma2.ar}$ against $\val{app.h.sigma2.ar}$ in the hierarchical model) and the interval for the common effect is wide. The hierarchical and clustering models lie between the two extremes, much closer to complete pooling of the treatment effects than to no pooling, which is what the small estimated between-patient spread implies.

\emph{Why the analyses differ.} The analyses in Figure~\ref{fig:forest} differ only in how much each patient's estimate borrows from the other patients: not at all without pooling, from every patient through the estimated between-patient standard deviation $\sigma_\beta$ in the hierarchical model, and from the patients in the same cluster and, through the estimated scale $\tau$ of the base distribution, from all patients in the clustering model. Because each patient contributes only a few weeks of noisy daily scores, the standard error of a separate estimate (about $0.49$) is several times larger than the estimated $\sigma_\beta$ and $\tau$ (about $0.1$). Both pooling models therefore pull every patient almost to the common mean, which is why they agree with each other and give much narrower intervals than the separate analysis.

\emph{Comparison with the original analysis.} \citet{roustit2018demand} analysed all three treatments with a gamma model for the RCS (truncated at 10, logarithmic link), adjusted for sex, age, daily outdoor temperature and humidity, calcium-channel blocker use and secondary Raynaud phenomenon, with a random intercept and random slopes for each dose by patient; the model had no block, period or time effects and no autocorrelation. For the RCS with 40\,mg they reported an aggregated relative variation of $0.92$ (95\% credible interval $0.81$ to $1.04$), that is, an absolute change of $-0.14$ points ($-0.33$ to $0.07$), and a probability of superiority over placebo of 90.6\% (their Table~S1). Our pooling models give a similar average effect, $\bar\beta$ about $-0.08$ with intervals of similar width (Table~\ref{tab:app}), and a somewhat lower probability that it favours sildenafil (\val{app.pneg.min} to \val{app.pneg.max}). The analyses differ for the individual patients. Roustit et al.\ reported substantial heterogeneity; their individual probabilities of superiority for the RCS with 40\,mg ranged from 20.5\% to 98.8\%, and only patient~31 exceeded 95\% (relative variation $0.71$, $0.41$ to $0.99$). The same patient has the most negative separate estimate in our data and is the only one that our no-pooling reference declares to benefit. In our hierarchical and clustering models, by contrast, patient~31 is not distinguished from the others (posterior probability of benefit \val{app.p31.pool.min} to \val{app.p31.pool.max}), because the estimated between-patient standard deviation, about $0.1$ RCS points against a mean placebo score of \val{app.rcs.placebo}, is small compared with each patient's sampling error. The prior of Roustit et al.\ for the random-effect variances was uniform on $[0.01, 5]$, so the between-patient standard deviation of the logarithm of the treatment effect could not fall below $0.1$, that is, a relative spread of about 10\%; this limits how strongly their model can pool the individual estimates and may explain part of the difference. Their heterogeneity statement also covers attack frequency and duration and the 80\,mg dose, which we did not analyse.

\input{tables/app_table.tex}

\section{Discussion}
\label{sec:disc}
We have described a home--host clustering model for patient-specific treatment effects in series of N-of-1 trials, with a proper base distribution and Metropolis--Hastings moves derived from detailed balance, and compared it with the hierarchical model on identical datasets. Because home values are shrunk toward a common mean with an estimated spread, the model contains the hierarchical model as the special case in which every patient is a home ($p_c=0$), and complete pooling as the case of a single cluster ($p_c=1$). It can therefore pool both within clusters and across them, and $p_c$ sets where between these two models it lies. A cluster move that moves a home together with its guests, with a split as its reverse, lets the sampler cover the whole range of $p_c$.

How much local borrowing helps depends on the pattern of heterogeneity. Of the 80 settings of the second study (five patterns of heterogeneity, four designs, with and without autocorrelation and nuisance effects), the clustering model with $p_c=0.3$ was significantly more accurate than the hierarchical model in \val{s2.better.pc03.of80}. The gain was largest when a few patients differ clearly from a homogeneous majority (rare responders: \val{s2.redall.rare.min}\% to \val{s2.redall.rare.max}\% lower RMSE over the 16 settings with this pattern, with higher coverage in each), substantial when effects fall into groups (\val{s2.redall.near.min}\% to \val{s2.redall.near.max}\% for near-ties), and smaller but present for tied, continuous and null effects. In the first study the gain grew with the number of patients (up to \val{s1.red.max}\% with $N=20$) but disappeared when the effects were compressed into a narrow range. The clustering model is thus a safe alternative to the hierarchical model, and its advantage is largest in the situation that N-of-1 trials are designed to detect.

A hierarchical model is a fair comparator only if its between-patient variance is estimated. With the variance fixed at a large value the model becomes an almost separate analysis of each patient\ifNP: in the second study this reference had an RMSE \val{np.inc.het.min}\% to \val{np.inc.het.max}\% higher than the hierarchical model when effects were heterogeneous and \val{np.inc.null.min}\% to \val{np.inc.null.max}\% higher when they were null\fi. In the Raynaud data such an analysis produced apparently significant individual effects for four patients, although the separate estimates vary no more than sampling error predicts. When the variance is estimated, the data show almost no heterogeneity and none of the models identifies an individual responder. We recommend that hierarchical comparators always estimate the between-patient variance, with a weakly informative prior such as the half-Cauchy \citep{gelman2006prior}.

The home--host prior is one member of the family of product partition models, and other members, such as the partition prior of a Dirichlet-process mixture \citep{ferguson1973bayesian}, could be combined with the same proper base distribution. Our results show that local borrowing improves on global borrowing; how much of this gain depends on the particular partition prior, rather than on the number of clusters it expects, is a question for further work. Other forms of local borrowing, such as exchangeability--nonexchangeability and multisource exchangeability models \citep{neuenschwander2016robust,kaizer2018bayesian}, were not compared here either. The home--host formulation has practical advantages: its single parameter $p_c$ is the conditional prior probability of joining a particular other patient, Proposition~\ref{prop:partition} gives the implied prior on $K$ in closed form, and the moves are simple to implement and to verify.

Proposition~\ref{prop:partition} also guides the choice of $p_c$: it shows that $p(\bm\zeta)\propto r^{N-K}$ favours many clusters for every value of $p_c$ that is not close to 1: even with $p_c=0.9$ the prior probability of a single cluster among ten patients is below $0.002$, and only in the limit $p_c=1$ does the prior put all patients in one cluster. Larger $p_c$ improved accuracy for rare responders and near-ties but worsened calibration (lowest coverage $\val{s2.cov.pc09.min}$ with $p_c=0.9$, against $\val{s2.cov.pc03.min}$ with $p_c=0.3$ and $\val{s2.cov.pc01.min}$ with $p_c=0.1$) and slowed mixing. We recommend $p_c=0.3$ as a default and $p_c=0.1$ when calibrated intervals for individual patients are the priority. The posterior number of clusters can mostly reflect the prior, as in the Raynaud data, where the posterior and prior means were both about 15; in such cases the estimated partition should not be interpreted, and the co-clustering matrix together with the between-cluster scale $\tau$ is more informative. A hyperprior on $p_c$ is a natural extension.

The clustering model's intervals were narrower than those of the hierarchical model. Their coverage was close to nominal in most settings but too low when the true effects were compressed into a narrow range (\val{s1.cov.c.b2.min} to \val{s1.cov.c.b2.max} in the first study), mainly for the patients with the most extreme effects, which are merged with their neighbours. Coverage was evaluated for fixed true effects, and any estimator that shrinks is expected to cover extreme values less often than central ones; the hierarchical model showed the same pattern to a smaller degree. Analysts who use the model to decide whether an individual patient benefits should check calibration in simulations that resemble their own trial.

Daily outcomes within a treatment period are rarely independent; in the Raynaud data the lag-one autocorrelation was about $\val{app.rho}$. In our simulations, ignoring an autocorrelation of $0.4$ made the hierarchical model's credible intervals \val{ar.narrow.min}\% to \val{ar.narrow.max}\% too narrow (coverage about \val{ar.hind.cov.round}) and reduced its accuracy.\ifCIND{} The same happened to the clustering model, whose intervals were \val{ar.cnarrow.min}\% to \val{ar.cnarrow.max}\% too narrow (coverage about \val{ar.cind.cov.round}).\fi{} Modelling the AR(1) structure within periods restored coverage, cost almost nothing when there was no autocorrelation, and should be the default when individual treatment decisions are made from the intervals.

This study has several limitations. Both $\bm\mu$ and $\bm\beta$ are clustered with the same $p_c$, so that $p_c=1$ pools the baselines as well as the treatment effects, and we fixed the scale of the proposal for new home values (return home and split) at 1. Diagnostics from four chains were satisfactory for $p_c\le0.3$, but the chains were started from the same initial values, and mixing was slower with $p_c=0.9$. The simulations used up to 20 patients and 10 blocks, an error variance of 1 and the same number of blocks for every patient; larger series and unequal numbers of blocks per patient, as in the Raynaud data, were not studied. The time trend is linear within a period and common to both treatments, so carry-over or a gradual onset of the treatment effect is not modelled. The RCS is skewed and bounded below by zero, and a normal outcome model is an approximation.\ifARstationary\else\ Finally, the AR(1) errors of the simulated data start each period at the innovation variance, whereas the fitted model assumes a stationary start; in a check with 200 paired datasets generated both ways, this changed coverage by $0.001$ and left the estimates of $\rho$ and $\sigma^2$ essentially unbiased.\fi\ifCIND{} The spike-and-slab priors on the nuisance effects give intervals that under-cover small non-zero period and block effects (Section~\ref{app:nuis} of the Supplementary Material); this does not affect the treatment effects, but continuous priors are preferable when these effects are of interest in themselves.\fi

In summary, local borrowing through a home--host clustering prior with a proper, estimated base distribution improves the estimation of patient-specific treatment effects, most when a few patients respond differently from the rest, and was never meaningfully worse than a hierarchical model with an estimated between-patient variance. Comparisons should always use a hierarchical model whose between-patient variance is estimated, and within-period autocorrelation should be modelled.

\section*{Data and code availability}
The Raynaud data are available from the Dryad Digital Repository \citep{roustit2018data}. The R package \textsf{BayesClustNof1} (version 0.3.0), which implements both models and was used for all results in this article, is available at \url{https://github.com/abdullah-al-mamun-stat/BayesClustNof1} and archived at Zenodo, \doilink{10.5281/zenodo.24647903} \citep{bayesclustnof1}. The simulation scripts (with seeds), the scripts that produce every table and number in this article, and the analysis scripts are archived at Zenodo, \doilink{10.5281/zenodo.24664458} \citep{reprodata2026}; with the saved simulation results included, every table, figure and number can be rebuilt without rerunning the simulations. No new data were collected for this study.

\section*{Conflict of interest}
The authors declare no conflicts of interest.

\begin{acks}[Acknowledgments]
Portions of this research were conducted with high performance computing resources provided by the Louisiana Optical Network Infrastructure (\url{https://loni.org}).
\end{acks}

\begin{funding}
This research received no specific grant from any funding agency in the public, commercial or not-for-profit sectors.
\end{funding}

\bibliographystyle{ba2}
\bibliography{references}

\clearpage
\setcounter{section}{0}\setcounter{table}{0}\setcounter{figure}{0}\setcounter{equation}{0}
\renewcommand{\thesection}{S\arabic{section}}
\renewcommand{\thetable}{S\arabic{table}}
\renewcommand{\theequation}{S\arabic{equation}}
\renewcommand{\thefigure}{S\arabic{figure}}
\renewcommand{\theHsection}{S\arabic{section}}
\renewcommand{\theHtable}{S\arabic{table}}
\renewcommand{\theHequation}{S\arabic{equation}}
\renewcommand{\theHfigure}{S\arabic{figure}}
\begin{center}
{\Large\bfseries Supplementary Material}
\end{center}
\addcontentsline{toc}{section}{Supplementary Material}

\noindent This Supplementary Material contains the derivation of the acceptance probabilities of the clustering moves (Section S1), the estimation of the nuisance parameters in Simulation study 2 (Section S2), results by design (Section S3) and the checks of the samplers and of the reproducibility of the results (Section S4). Equations, tables and sections without the prefix S refer to the main paper.

\section{Detailed balance for the clustering moves}
\label{app:db}
Let $x$ be a state with $K$ homes in which $i$ and $j$ are homes, $C_i$ has $n_i$ members and $C_j$ has $n_j$, and let $x'$ be the state in which all members of $C_i$ are guests of $j$. The cluster move from $x$ to $x'$ picks $i$ (probability $\frac1N$), chooses the cluster move rather than the split (probability $\frac12$) and picks $j$ among the other $K-1$ homes, so it is proposed with probability $\frac1N\cdot\frac12\cdot\frac1{K-1}$. In $x'$ the former home $i$ is a guest, so that $N-K$ is larger by one and the prior $r^{N-K}$ gains one factor $r$, and there is one home value fewer; the ratio of target densities is therefore
\[
\frac{\pi(x')}{\pi(x)}=\prod_{l\in C_i}\frac{L_l(b_j)}{L_l(b_i)}\cdot r\cdot\frac{1}{g(b_i)}.
\]
The reverse move must restore $C_i$ with home $i$ and value $b_i$, and it depends on $n_i$.

\emph{Home without guests ($n_i=1$).} The reverse move is a return home: it picks $i$ (probability $\frac1N$), chooses return home (probability $\frac12$) and proposes $u=b_i$ with density $q(b_i\mid b_j)$. Hence
\[
R_{\text{cluster}}=\frac{\pi(x')}{\pi(x)}\cdot\frac{\frac1N\cdot\frac12\,q(b_i\mid b_j)}{\frac1N\cdot\frac12\cdot\frac1{K-1}}
=\frac{L_i(b_j)}{L_i(b_i)}\,r\,\frac{(K-1)\,q(b_i\mid b_j)}{g(b_i)}.
\]

\emph{Home with guests ($n_i\ge2$).} In $x'$, $j$ has $G=n_j+n_i-1$ guests. The reverse move is a split: it picks $j$ (probability $\frac1N$), chooses the split (probability $\frac12$), the subset $S=C_i$ (probability $\frac{1}{2^G-G-1}$, the number of subsets of $j$'s guests with at least two members), and the new home $i$ in it (probability $\frac1{n_i}$), and proposes $u=b_i$ with density $q(b_i\mid b_j)$. Hence
\[
R_{\text{cluster}}=\frac{\pi(x')}{\pi(x)}\cdot\frac{\frac1N\cdot\frac12\cdot\frac{1}{2^G-G-1}\cdot\frac1{n_i}\,q(b_i\mid b_j)}{\frac1N\cdot\frac12\cdot\frac1{K-1}}
=r\prod_{l\in C_i}\frac{L_l(b_j)}{L_l(b_i)}\;\frac{(K-1)\,q(b_i\mid b_j)}{(2^G-G-1)\,n_i\,g(b_i)}.
\]
Together these give~(4). The ratios of the reverse moves follow by exchanging $x$ and $x'$: a return home or a split from a state with $K$ homes leads to a state with $K+1$ homes, from which the cluster move that undoes it picks the new home and then its old home among the other $K$ homes, so that~(6) and~(5) are the reciprocals of~(4) written with $K+1$ in place of $K$ (and $|S|$ in place of $n_i$). A switch keeps the number of homes, guests and home values fixed and is proposed with the same probability $\frac1N\cdot\frac12\cdot\frac1{K-1}$ in both directions, so only the likelihood ratio remains in~(7).

Each change of the partition can be proposed by only one kind of move: one patient joining another cluster by a cluster move of a home without guests, two or more patients joining by a cluster move of a home with guests, one patient leaving by a return home, two or more leaving together by a split, and a guest changing host by a switch. Each pair of states connected by a move is therefore connected by exactly one move in the reverse direction, and the acceptance ratios above give detailed balance for every pair. Because the number of home values changes with $K$, the cluster move, split and return home are reversible-jump moves \citep{green1995reversible} with an identity map and unit Jacobian.

\ifCIND
\section{Nuisance parameters in Simulation study 2}
\label{app:nuis}
Tables~\ref{tab:nuis} and~\ref{tab:nuis_ar} report the estimation of the parameters other than $\bm\beta$: the time trend $\alpha$, the period effect $\delta$, the block effects $\bm\gamma$, the baselines $\bm\mu$ and the error variance $\sigma^2$. They come from a separate run that refitted H, H-ind and C to the same datasets with the same seeds (its $\bm\beta$ results reproduced the main run; Table~\ref{tab:verify}) and also fitted C-ind.

\input{tables/supp_sim2_nuis.tex}

\input{tables/supp_sim2_nuis_ar.tex}
\fi

\section{Results by design}
\label{app:pc}
Table~\ref{tab:pc_design} breaks down Table~3 by the number of patients $N$ and of blocks $B$\ifCIND, and Table~\ref{tab:ar1_design} does the same for the autocorrelated data of Table~4\fi.

\input{tables/supp_sim2_pc_design.tex}

\ifCIND
\input{tables/supp_sim2_ar1_design.tex}

\begin{figure}[tbp]\centering
\includegraphics[width=\linewidth]{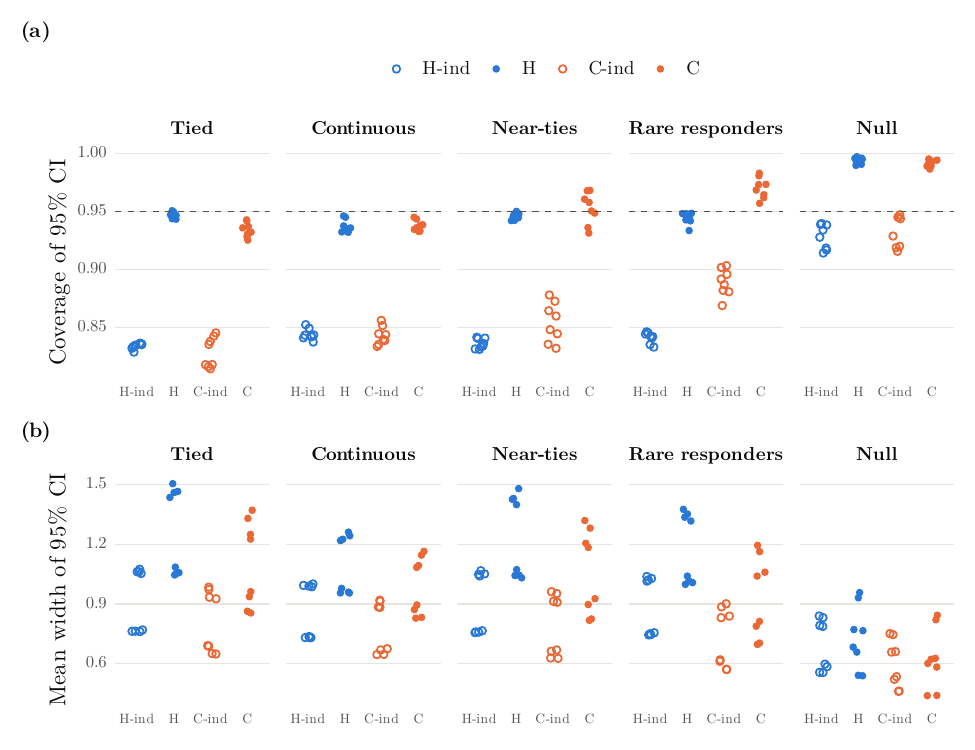}
\caption{Autocorrelated errors ($\rho=0.4$; Simulation study 2): coverage (a) and mean width (b) of the 95\% credible intervals of $\bm\beta$ in each of the 40 cells (\val{run.S} datasets each), for the hierarchical and clustering ($p_c=0.3$) models with AR(1) errors (H, C) and assuming independent errors (H-ind, C-ind). Dashed line: nominal coverage.}
\label{fig:ar1}
\end{figure}
\fi

\clearpage

\section{Verification of the implementation}
\label{app:verify}
Table~\ref{tab:verify} summarizes the checks. For the partition check, data for $N=4$ patients were generated, the posterior probability of each of the 15 partitions of $\{1,2,3,4\}$ was computed exactly by integrating the cluster values, $m$ and $\tau$ numerically, and compared with the frequency of each partition in a long run of the sampler. The R and C++ implementations use the same order of uniform, normal, gamma and beta draws, select one of several candidates uniformly as the integer part of $u$ times the number of candidates, with $u\sim U(0,1)$, rather than through library sampling routines, and accumulate sums in extended precision in the same order, so that their chains coincide exactly.

{\small
\begin{longtable}{p{0.42\linewidth}p{0.50\linewidth}}
\caption{Checks of the samplers and of the reproducibility of the results.}\label{tab:verify}\\
\toprule
Check & Result \\
\midrule
\endfirsthead
\multicolumn{2}{l}{\normalsize\textbf{Table~\ref{tab:verify}} (continued)}\\[2pt]
\toprule
Check & Result \\
\midrule
\endhead
\midrule
\multicolumn{2}{r}{\emph{continued on next page}}\\
\endfoot
\bottomrule
\endlastfoot
Sampler for the clustering model vs.\ exact posterior over 15 partitions ($N=4$, $m$ and $\tau$ estimated) & largest absolute difference $0.0014$ ($p_c=0.3$) and $0.0015$ ($p_c=0.9$) \\
Sampler for the clustering model vs.\ exact posterior, $N=4$ to $6$ (up to 203 partitions), $p_c=0.3$ to $0.99$ & total variation $\le0.014$; a version with the reverse-split terms left out: $0.104$; the cluster move without the split: $0.11$ to $0.53$ \\
Proposal probabilities of each move and its reverse in the code (every state with $N=4$ and $5$; $10^6$ proposals per state) vs.\ those in~(4)--(7) & agree for all 2{,}916 moves (mean $z$ by kind of move between $-0.15$ and $0.15$, SD about 1); every move has its reverse \\
Collapsed spike-and-slab inclusion probability vs.\ exact value & $0.323$ vs.\ $0.322$ \\
Half-Cauchy scale-mixture sampler vs.\ exact prior and posterior quantiles & agreement within Monte Carlo error (e.g.\ prior median $0.993$ vs.\ $1.000$; posterior median $0.405$ vs.\ $0.404$) \\
Prais--Winsten AR(1) likelihood vs.\ multivariate normal likelihood & equal to eight decimals \\
R vs.\ C++ draws (hierarchical model with estimated and with fixed variances; clustering model with $p_c=0$, $0.5$, $0.9$ and $1$; with and without AR(1) errors) & identical (maximum absolute difference $0$) \\
Clustering model with $p_c=0$ and with $p_c=10^{-8}$ vs.\ hierarchical model, same data ($p_c=0$: simulated, $N=10$, 8 chains of 20{,}000 iterations, and Raynaud data, $N=38$, 8 chains of 50{,}000; $p_c=10^{-8}$: Raynaud data, 8 chains of 100{,}000) & $p_c=0$: $K=N$ in every draw, and posterior means of $\bar\beta$, $\beta_1$, the between-patient SD and $\rho$ agree within Monte Carlo error ($|z|\le1.7$); $p_c=10^{-8}$: posterior means of $\bar\beta$, $\beta_{31}$ and the between-patient SD agree ($|z|\le1.3$) \\
Clustering model with $p_c=1$ vs.\ complete pooling (the hierarchical model fitted to all data as one patient; independent errors; simulated and Raynaud data, 8 chains of 40{,}000 iterations) & $K=1$ in every draw after burn-in; posterior means of $\beta$, $\mu$, $\sigma^2$ and $\alpha$ and the posterior SD of $\beta$ agree ($|z|\le1.5$) \\
R package \textsf{BayesClustNof1} 0.3.0 vs.\ the saved fits of Section~6 (hierarchical, clustering, no pooling and complete pooling; independent and AR(1) errors) & all posterior draws identical \\
Simulation results on the cluster vs.\ the same replications rerun on a different machine (replications 1--5 of all 20 cells, $N=10$, $B=5$; 1{,}000 model fits, 3{,}000 values) & coverage identical; RMSE and width within $7\times10^{-14}$ \\
\ifCIND Add-on run (C-ind and nuisance parameters): refits of H, H-ind and C vs.\ the main run (\val{cind.nrefit} model fits) & identical (maximum absolute difference \val{cind.repro}) \\ \fi
\end{longtable}
}
\end{document}

%% file: tables/numbers.tex
\NPtrue
\CINDtrue
\ARstationarytrue
\setval{s1.red.b1.10.5}{6}
\setval{s1.red.b1.10.10}{7}
\setval{s1.red.b1.20.5}{18}
\setval{s1.red.b1.20.10}{22}
\setval{s1.red.b3.min}{10}
\setval{s1.red.b3.max}{36}
\setval{s1.red.max}{36}
\setval{s1.pct.b2.min}{$-5\%$}
\setval{s1.pct.b2.max}{$+1\%$}
\setval{s1.nuis.range}{0.02}
\setval{s1.nuis.cov}{0.015}
\setval{s1.nuis.gain}{2}
\setval{s1.better}{85}
\setval{s1.worse}{3}
\setval{s1.nscen}{96}
\setval{s1.maxinc}{0.002}
\setval{s1.narrow.min}{10}
\setval{s1.narrow.max}{31}
\setval{s1.cov.c.b13.min}{0.928}
\setval{s1.cov.c.b13.max}{0.964}
\setval{s1.cov.h.b13.min}{0.946}
\setval{s1.cov.h.b13.max}{0.950}
\setval{s1.cov.c.b2.min}{0.867}
\setval{s1.cov.c.b2.max}{0.914}
\setval{s1.cov.h.b2.min}{0.931}
\setval{s1.cov.h.b2.max}{0.944}
\setval{s1.pp.c.ext.min}{0.69}
\setval{s1.pp.c.ext.max}{0.85}
\setval{s1.pp.h.ext.min}{0.85}
\setval{s1.pp.h.ext.max}{0.90}
\setval{s1.pp.c.mid.min}{0.84}
\setval{s1.pp.h.mid.min}{0.92}
\setval{s1.pp.ext.lo}{-0.3}
\setval{s1.pp.ext.hi}{0.6}
\setval{cind.nrefit}{320{,}000}
\setval{cind.repro}{$0$}
\setval{prior.K10}{5.35}
\setval{prior.K20}{9.23}
\setval{K.dev.max}{16}
\setval{K.c.10.min}{4.7}
\setval{K.c.10.max}{5.6}
\setval{K.c.20.min}{7.7}
\setval{K.c.20.max}{9.5}
\setval{dB.min}{27}
\setval{dB.max}{39}
\setval{dN.h.max}{5}
\setval{dN.h.null.min}{29}
\setval{dN.h.null.max}{30}
\setval{dN.c.min}{9}
\setval{dN.c.max}{20}
\setval{dN.c.null.min}{34}
\setval{dN.c.null.max}{35}
\setval{dN.np.max}{3}
\setval{fac.nuis.cov}{0.01}
\setval{fac.nuis.gain}{1.5}
\setval{fac.nuis.K}{0.1}
\setval{fac.nuis.fpr}{1}
\setval{fac.cov.h}{0.015}
\setval{fac.cov.cN.max}{0.030}
\setval{fac.K.N.min}{3.1}
\setval{fac.K.N.max}{4.0}
\setval{fac.K.Brho}{0.7}
\setval{fac.gainN.min}{3}
\setval{fac.gainN.max}{17}
\setval{fac.gainB.clu.max}{15}
\setval{fac.gainB.nr.min}{3}
\setval{fac.gainB.unc}{2}
\setval{fac.fpr.c.r0.small}{0.030}
\setval{fac.fpr.c.r0.large}{0.020}
\setval{fac.fpr.c.r4.small}{0.043}
\setval{fac.fpr.c.r4.large}{0.022}
\setval{fac.fpr.h.min}{0.054}
\setval{fac.fpr.h.max}{0.061}
\setval{s2.red.tied.min}{6}
\setval{s2.red.tied.max}{22}
\setval{s2.red.cont.min}{7}
\setval{s2.red.cont.max}{14}
\setval{s2.red.near.min}{15}
\setval{s2.red.near.max}{35}
\setval{s2.red.rare.min}{35}
\setval{s2.red.rare.max}{49}
\setval{s2.red.null.min}{9}
\setval{s2.red.null.max}{16}
\setval{s2.ex.tied.c}{0.243}
\setval{s2.ex.rare.c}{0.163}
\setval{s2.better.pc01}{80}
\setval{s2.worse.pc01}{0}
\setval{s2.worse.pc01.w}{none}
\setval{s2.cov.pc01.min}{0.935}
\setval{s2.cov.pc01.max}{0.997}
\setval{s2.rmse.all.pc01}{0.190}
\setval{s2.better.pc03}{80}
\setval{s2.worse.pc03}{0}
\setval{s2.worse.pc03.w}{none}
\setval{s2.cov.pc03.min}{0.925}
\setval{s2.cov.pc03.max}{0.997}
\setval{s2.rmse.all.pc03}{0.183}
\setval{s2.better.pc05}{80}
\setval{s2.worse.pc05}{0}
\setval{s2.worse.pc05.w}{none}
\setval{s2.cov.pc05.min}{0.910}
\setval{s2.cov.pc05.max}{0.997}
\setval{s2.rmse.all.pc05}{0.181}
\setval{s2.better.pc09}{70}
\setval{s2.worse.pc09}{9}
\setval{s2.worse.pc09.w}{9}
\setval{s2.cov.pc09.min}{0.846}
\setval{s2.cov.pc09.max}{0.997}
\setval{s2.rmse.all.pc09}{0.180}
\setval{s2.better.pc1}{8}
\setval{s2.worse.pc1}{72}
\setval{s2.worse.pc1.w}{72}
\setval{s2.cov.pc1.min}{1.000}
\setval{s2.cov.pc1.max}{1.000}
\setval{s2.rmse.all.pc1}{0.600}
\setval{s2.better.pc03.of80}{all 80}
\setval{s2.cov.h.min}{0.932}
\setval{s2.cov.h.max}{0.998}
\setval{s2.rmse.all.h}{0.225}
\setval{s2.cov.pc03.max2}{1.00}
\setval{s2.cov.pc03.min2}{0.93}
\setval{s2.cov.pc03.minwhere}{tied effects with $N=10$, $B=5$}
\setval{s2.redall.tied.min}{3}
\setval{s2.redall.tied.max}{23}
\setval{s2.redall.cont.min}{7}
\setval{s2.redall.cont.max}{15}
\setval{s2.redall.near.min}{8}
\setval{s2.redall.near.max}{36}
\setval{s2.redall.rare.min}{21}
\setval{s2.redall.rare.max}{49}
\setval{s2.redall.null.min}{8}
\setval{s2.redall.null.max}{16}
\setval{s2.redall.min}{3}
\setval{s2.redall.max}{49}
\setval{s2.worse.pc09.desc}{, all with $N=10$: eight with tied effects and one with continuous effects (largest RMSE increase 0.022)}
\setval{pc1.worse.het}{64}
\setval{pc1.nhet}{64}
\setval{pc1.worse.null}{8}
\setval{pc1.better.null}{8}
\setval{pc1.rmse.het.min}{0.469}
\setval{pc1.rmse.het.max}{0.978}
\setval{pc1.rmse.null}{0.097}
\setval{np.worse}{80}
\setval{np.better}{0}
\setval{np.worse.of80}{all 80}
\setval{np.inc.het.min}{1}
\setval{np.inc.het.max}{21}
\setval{np.inc.null.min}{142}
\setval{np.inc.null.max}{257}
\setval{np.cov.min}{0.946}
\setval{np.cov.max}{0.956}
\setval{np.rmse.all}{0.274}
\setval{n.pcdrow}{4{,}000}
\setval{pcd.tied10.pc09}{0.330 and 0.236}
\setval{pcd.tied10.h}{0.312 and 0.223}
\setval{pcd.pc03.gap}{0.006}
\setval{ar.rho0.covdiff}{0.001}
\setval{ar.rho0.widthdiff}{0.7}
\setval{n.ardrow}{2{,}000}
\setval{ard.cov.min}{0.84}
\setval{ard.cov.max}{0.87}
\setval{ard.narrow.min}{22}
\setval{ard.narrow.max}{27}
\setval{ard.costC.10.min}{1}
\setval{ard.costC.10.max}{3}
\setval{ard.costC.20.min}{5}
\setval{ard.costC.20.max}{9}
\setval{ar.rho.min}{0.39}
\setval{ar.rho.max}{0.41}
\setval{ar.cov.h.min}{0.932}
\setval{ar.cov.h.max}{0.997}
\setval{ar.cov.c.min}{0.925}
\setval{ar.cov.c.max}{0.996}
\setval{ar.hind.cov.min}{0.834}
\setval{ar.hind.cov.max}{0.844}
\setval{ar.hind.cov.round}{0.84}
\setval{ar.narrow.min}{22}
\setval{ar.narrow.max}{28}
\setval{ar.hind.worse}{34}
\setval{ar.hind.better}{0}
\setval{ar.ncell}{40}
\setval{ar.c.better}{40}
\setval{ar.cost.max}{0.001}
\setval{ar.cind.cov.min}{0.828}
\setval{ar.cind.cov.max}{0.889}
\setval{ar.cind.cov.round}{0.85}
\setval{ar.cnarrow.min}{21}
\setval{ar.cnarrow.max}{26}
\setval{ar.cind.worse}{32}
\setval{ar.cind.better}{3}
\setval{ar.ccost.max}{0.001}
\setval{ar.cind.vs.hind.better}{40}
\setval{ar.cind.vs.hind.worse}{0}
\setval{ar.cind.vs.hind.desc}{in all 40 cells}
\setval{ar.K.c}{7.2}
\setval{ar.K.cind}{7.3}
\setval{ar.K.c.10}{5.3}
\setval{ar.K.cind.10}{5.4}
\setval{ar.K.c.20}{9.1}
\setval{ar.K.cind.20}{9.2}
\setval{ar.Kdiff.min}{0.0}
\setval{ar.Kdiff.max}{0.2}
\setval{det.sens.min}{0.955}
\setval{det.fpr.rare.c.min}{0.018}
\setval{det.fpr.rare.c.max}{0.044}
\setval{det.fpr.null.c.min}{0.007}
\setval{det.fpr.null.c.max}{0.017}
\setval{det.fpr.rare.h.min}{0.052}
\setval{det.fpr.rare.h.max}{0.066}
\setval{det.fpr.null.h.min}{0.005}
\setval{det.fpr.null.h.max}{0.015}
\setval{det.fpr.rare.np.min}{0.047}
\setval{det.fpr.rare.np.max}{0.052}
\setval{det.fpr.null.np.min}{0.045}
\setval{det.fpr.null.np.max}{0.056}
\setval{det.fpr.rare.hind.min}{0.130}
\setval{det.fpr.rare.hind.max}{0.145}
\setval{det.fpr.null.hind.min}{0.053}
\setval{det.fpr.null.hind.max}{0.077}
\setval{det.fpr.rare.cind.min}{0.086}
\setval{det.fpr.rare.cind.max}{0.112}
\setval{det.fpr.null.cind.min}{0.046}
\setval{det.fpr.null.cind.max}{0.074}
\setval{n.nurow}{5{,}000}
\setval{nu.cov.min}{0.728}
\setval{nu.cov.max}{0.955}
\setval{nu.s2cov.min}{0.941}
\setval{nu.s2cov.max}{0.950}
\setval{nu.hc.maxdiff}{10}
\setval{nu.rmse.alpha.h.small}{0.024}
\setval{nu.rmse.alpha.h.large}{0.012}
\setval{nu.rmse.alpha.c.small}{0.024}
\setval{nu.rmse.alpha.c.large}{0.012}
\setval{nu.rmse.delta.h.small}{0.177}
\setval{nu.rmse.delta.h.large}{0.043}
\setval{nu.rmse.delta.c.small}{0.172}
\setval{nu.rmse.delta.c.large}{0.042}
\setval{nu.rmse.gamma.h.small}{0.228}
\setval{nu.rmse.gamma.h.large}{0.162}
\setval{nu.rmse.gamma.c.small}{0.227}
\setval{nu.rmse.gamma.c.large}{0.161}
\setval{nu.rmse.mu.h.small}{0.261}
\setval{nu.rmse.mu.h.large}{0.178}
\setval{nu.rmse.mu.c.small}{0.235}
\setval{nu.rmse.mu.c.large}{0.147}
\setval{nu.rmse.sigma2.h.small}{0.063}
\setval{nu.rmse.sigma2.h.large}{0.029}
\setval{nu.rmse.sigma2.c.small}{0.062}
\setval{nu.rmse.sigma2.c.large}{0.029}
\setval{nu.cov.alpha.min}{0.949}
\setval{nu.cov.alpha.max}{0.955}
\setval{nu.cov.delta.min}{0.804}
\setval{nu.cov.delta.max}{0.949}
\setval{nu.cov.gamma.min}{0.728}
\setval{nu.cov.gamma.max}{0.781}
\setval{nu.cov.mu.min}{0.816}
\setval{nu.cov.mu.max}{0.925}
\setval{nu.cov.sigma2.min}{0.941}
\setval{nu.cov.sigma2.max}{0.950}
\setval{nu.inc.gamma.min}{0.60}
\setval{nu.inc.gamma.max}{0.76}
\setval{nu.inc.delta.small}{0.60}
\setval{nu.cov.delta.small}{0.80}
\setval{nu.inc.delta.large}{1.00}
\setval{nu.cov.delta.large}{0.95}
\setval{nu.rmse.mu.c.min}{0.147}
\setval{nu.rmse.mu.c.max}{0.235}
\setval{nu.rmse.mu.h.min}{0.178}
\setval{nu.rmse.mu.h.max}{0.261}
\setval{nu.inc.nz.min}{0.60}
\setval{nu.inc.nz.max}{1.00}
\setval{nu.inc.z.max}{0.03}
\setval{n.nuarow}{20{,}000}
\setval{nu.ar.cov.ind.min}{0.623}
\setval{nu.ar.cov.ind.max}{0.901}
\setval{nu.ar.cov.ar.min}{0.746}
\setval{nu.ar.cov.ar.max}{0.952}
\setval{nu.ar.cov.alpha.hind}{0.90}
\setval{nu.ar.cov.alpha.h}{0.95}
\setval{nu.ar.cov.gamma.hind}{0.62}
\setval{nu.ar.cov.gamma.h}{0.75}
\setval{nu.s2.ind.min}{1.16}
\setval{nu.s2.ind.max}{1.17}
\setval{nu.s2.ar.min}{1.01}
\setval{nu.s2.ar.max}{1.01}
\setval{mcse.rmse}{0.0016}
\setval{mcse.cov}{0.005}
\setval{conv.ndata}{100}
\setval{conv.rhat.beta}{1.008}
\setval{conv.rhat.scale}{1.010}
\setval{conv.rhat.K}{1.003}
\setval{conv.ess.min}{1{,}000}
\setval{conv.ess5.c}{357}
\setval{conv.rhat.pc09}{1.03}
\setval{conv.pc09.where}{tied effects, $N=20$, $B=10$}
\setval{time.c.small}{1.3}
\setval{time.c.large}{6.7}
\setval{time.h.small}{0.8}
\setval{time.h.large}{5.9}
\setval{run.S}{1{,}000}
\setval{run.iter}{20{,}000}
\setval{run.keep}{10{,}000}
\setval{run.burn}{10{,}000}
\setval{n.s1}{96{,}000}
\setval{n.s2}{80{,}000}
\setval{n.total}{176{,}000}
\setval{n.s2fits}{720{,}000}
\setval{n.s1row}{8{,}000}
\setval{n.s2row}{1{,}000}
\setval{n.pcrow}{16{,}000}
\setval{n.arrow}{8{,}000}
\setval{n.models}{nine}

%% file: tables/numbers_app.tex
\setval{app.bbar.min}{-0.09}
\setval{app.bbar.max}{-0.08}
\setval{app.pneg.min}{0.78}
\setval{app.pneg.max}{0.85}
\setval{app.alpha.incl.max}{0.01}
\setval{app.delta.incl.min}{0.06}
\setval{app.delta.incl.max}{0.09}
\setval{app.g2}{-0.34}
\setval{app.g2.incl}{0.96}
\setval{app.g3}{-0.56}
\setval{app.g3.incl}{1.00}
\setval{app.rho}{0.22}
\setval{app.rho.lo}{0.16}
\setval{app.rho.hi}{0.28}
\setval{app.sigb.med}{0.10}
\setval{app.sigb.lo}{0.01}
\setval{app.sigb.hi}{0.33}
\setval{app.tau.med}{0.11}
\setval{app.tau.lo}{0.01}
\setval{app.tau.hi}{0.37}
\setval{app.K.c.med}{15}
\setval{app.K.c.lo}{12}
\setval{app.K.c.hi}{19}
\setval{app.K.c.mean}{15.4}
\setval{app.K.prior}{15.4}
\setval{app.nsig.pool}{0}
\setval{app.maxben}{0.85}
\setval{app.maxharm}{0.42}
\setval{app.width.min}{0.63}
\setval{app.width.max}{0.65}
\setval{app.np.widthratio}{3.0}
\setval{app.np.nsig}{1}
\setval{app.np.ben.ids}{31}
\setval{app.np.harm.ids}{16, 25 and 32}
\setval{app.np.ben.n}{1}
\setval{app.np.harm.n}{3}
\setval{app.np.b31}{$-1.50$ (95\% interval $-2.64$ to $-0.36$)}
\setval{app.np.b32}{$1.13$ (95\% interval $-0.04$ to $2.31$)}
\setval{app.np.delta.incl}{0.47}
\setval{app.cp.beta}{$-0.07$ (95\% interval $-0.29$ to $0.14$)}
\setval{app.cp.width}{0.42}
\setval{app.cp.sigma2}{4.30}
\setval{app.h.sigma2}{2.32}
\setval{app.cp.beta.ar}{$-0.09$ (95\% interval $-0.43$ to $0.26$)}
\setval{app.cp.width.ar}{0.69}
\setval{app.cp.sigma2.ar}{2.90}
\setval{app.h.sigma2.ar}{2.26}

%% file: tables/numbers_fig.tex
\setval{ex.rmse.np}{0.27}
\setval{ex.rmse.non.np}{0.27}
\setval{ex.rmse.resp.np}{0.29}
\setval{ex.resp.lo.np}{1.05}
\setval{ex.resp.hi.np}{1.81}
\setval{ex.width.np}{0.97}
\setval{ex.rmse.h}{0.24}
\setval{ex.rmse.non.h}{0.22}
\setval{ex.rmse.resp.h}{0.31}
\setval{ex.resp.lo.h}{0.94}
\setval{ex.resp.hi.h}{1.62}
\setval{ex.width.h}{0.93}
\setval{ex.rmse.c}{0.15}
\setval{ex.rmse.non.c}{0.14}
\setval{ex.rmse.resp.c}{0.18}
\setval{ex.resp.lo.c}{1.22}
\setval{ex.resp.hi.c}{1.48}
\setval{ex.width.c}{0.61}
\setval{ex.sim.resp}{0.50}
\setval{ex.sim.cross}{0.00}
\setval{ex.K}{8.2}
\setval{app.sim.min}{0.04}
\setval{app.sim.max}{0.07}
\setval{app.pben.min}{0.61}
\setval{app.pben.max}{0.79}
\setval{app.pben.np.min}{0.03}
\setval{app.pben.np.max}{0.98}
\setval{app.np.nben}{1}
\setval{app.np.nharm}{1}
\setval{app.p31.pool.min}{0.76}
\setval{app.p31.pool.max}{0.79}
\setval{app.rcs.placebo}{1.7}
\setval{fig.s2.nuisdiff}{1.5}
\setval{fig.s2.covdiff}{0.010}
\setval{fig.s2.ncell}{80}
\setval{fig.s2.ci.max}{-1.9}

%% file: tables/sim1_by_design.tex
\begin{table}[tbp]\centering
\caption{Simulation study 1: RMSE, coverage and mean width of 95\% credible intervals for $\bm\beta$, averaged over the eight nuisance-effect scenarios (\val{n.s1row} datasets per row). H: hierarchical model; C: clustering model with $p_c=0.3$. Difference: C $-$ H on the same datasets, mean with 95\% confidence interval; \%: difference relative to the RMSE of H.}
\label{tab:sim1design}\footnotesize
\resizebox{\linewidth}{!}{\begin{tabular}{llcccrcccc}\toprule
True effects & Design & RMSE H & RMSE C & Difference & \% & Cov.\ H & Cov.\ C & Width H & Width C\\
\midrule
$\bm\beta^{(1)}$ (base) & $N=10$, $B=5$ & 0.252 & 0.237 & $-0.015\ (-0.016,\ -0.014)$ & $-6$\% & 0.946 & 0.928 & 1.00 & 0.88\\
 & $N=10$, $B=10$ & 0.178 & 0.165 & $-0.012\ (-0.013,\ -0.012)$ & $-7$\% & 0.949 & 0.929 & 0.71 & 0.61\\
 & $N=20$, $B=5$ & 0.250 & 0.206 & $-0.044\ (-0.045,\ -0.044)$ & $-18$\% & 0.949 & 0.942 & 0.99 & 0.80\\
 & $N=20$, $B=10$ & 0.178 & 0.139 & $-0.039\ (-0.040,\ -0.039)$ & $-22$\% & 0.950 & 0.948 & 0.71 & 0.55\\
\midrule
$\bm\beta^{(2)}$ (compressed) & $N=10$, $B=5$ & 0.216 & 0.215 & $-0.001\ (-0.002,\ -0.001)$ & $0$\% & 0.931 & 0.901 & 0.82 & 0.73\\
 & $N=10$, $B=10$ & 0.165 & 0.163 & $-0.002\ (-0.002,\ -0.002)$ & $-1$\% & 0.938 & 0.914 & 0.64 & 0.58\\
 & $N=20$, $B=5$ & 0.207 & 0.208 & $0.001\ (0.001,\ 0.002)$ & $1$\% & 0.932 & 0.867 & 0.78 & 0.64\\
 & $N=20$, $B=10$ & 0.160 & 0.152 & $-0.007\ (-0.008,\ -0.007)$ & $-5$\% & 0.944 & 0.910 & 0.62 & 0.53\\
\midrule
$\bm\beta^{(3)}$ (spread out) & $N=10$, $B=5$ & 0.257 & 0.231 & $-0.026\ (-0.027,\ -0.025)$ & $-10$\% & 0.947 & 0.932 & 1.02 & 0.86\\
 & $N=10$, $B=10$ & 0.179 & 0.150 & $-0.029\ (-0.030,\ -0.028)$ & $-16$\% & 0.950 & 0.944 & 0.72 & 0.59\\
 & $N=20$, $B=5$ & 0.255 & 0.180 & $-0.076\ (-0.076,\ -0.075)$ & $-30$\% & 0.949 & 0.957 & 1.01 & 0.74\\
 & $N=20$, $B=10$ & 0.180 & 0.115 & $-0.065\ (-0.066,\ -0.065)$ & $-36$\% & 0.949 & 0.964 & 0.71 & 0.50\\
\bottomrule\end{tabular}}\end{table}

%% file: tables/sim2_main.tex
\begin{table}[tbp]\centering
\caption{Simulation study 2, independent errors in the data and non-zero nuisance effects (\val{n.s2row} datasets per row; every model fitted to the same datasets, with AR(1) errors). RMSE of the posterior means and coverage of 95\% credible intervals for $\bm\beta$. H: hierarchical; C: clustering with $p_c=0.3$; NP: no-pooling reference (between-patient variances fixed at 25). $\bar K$: posterior mean number of clusters of $\bm\beta$; the prior mean is \val{prior.K10} for $N=10$ and \val{prior.K20} for $N=20$. The true number of distinct values of $\bm\beta$ is 6 (tied), 2 (rare responders), 1 (null) and $N$ (continuous and near-ties, the latter around 3 centres).}
\label{tab:sim2}\footnotesize
\resizebox{\linewidth}{!}{\begin{tabular}{llccccccc}\toprule
 & & \multicolumn{3}{c}{RMSE} & \multicolumn{3}{c}{Coverage} & \multicolumn{1}{c}{$\bar K$}\\\cmidrule(lr){3-5}\cmidrule(lr){6-8}\cmidrule(lr){9-9}
Pattern & Design & H & C & NP & H & C & NP & C\\
\midrule
Tied & $N=10$, $B=5$ & 0.258 & 0.243 & 0.262 & 0.948 & 0.930 & 0.949 & 5.5\\
 & $N=10$, $B=10$ & 0.179 & 0.167 & 0.181 & 0.953 & 0.931 & 0.954 & 5.6\\
 & $N=20$, $B=5$ & 0.252 & 0.208 & 0.259 & 0.950 & 0.941 & 0.951 & 9.1\\
 & $N=20$, $B=10$ & 0.178 & 0.138 & 0.180 & 0.952 & 0.949 & 0.952 & 9.0\\
\midrule
Continuous & $N=10$, $B=5$ & 0.242 & 0.224 & 0.262 & 0.939 & 0.935 & 0.950 & 5.4\\
 & $N=10$, $B=10$ & 0.175 & 0.163 & 0.182 & 0.943 & 0.936 & 0.948 & 5.5\\
 & $N=20$, $B=5$ & 0.235 & 0.203 & 0.261 & 0.944 & 0.944 & 0.947 & 9.3\\
 & $N=20$, $B=10$ & 0.171 & 0.146 & 0.180 & 0.950 & 0.946 & 0.950 & 9.5\\
\midrule
Near-ties & $N=10$, $B=5$ & 0.261 & 0.221 & 0.266 & 0.945 & 0.941 & 0.947 & 5.3\\
 & $N=10$, $B=10$ & 0.177 & 0.135 & 0.179 & 0.955 & 0.957 & 0.956 & 5.1\\
 & $N=20$, $B=5$ & 0.248 & 0.177 & 0.257 & 0.949 & 0.969 & 0.951 & 9.0\\
 & $N=20$, $B=10$ & 0.177 & 0.115 & 0.180 & 0.952 & 0.968 & 0.951 & 8.7\\
\midrule
Rare responders & $N=10$, $B=5$ & 0.251 & 0.163 & 0.263 & 0.943 & 0.975 & 0.948 & 5.0\\
 & $N=10$, $B=10$ & 0.177 & 0.106 & 0.181 & 0.949 & 0.977 & 0.950 & 4.7\\
 & $N=20$, $B=5$ & 0.243 & 0.133 & 0.259 & 0.947 & 0.983 & 0.950 & 8.3\\
 & $N=20$, $B=10$ & 0.175 & 0.089 & 0.180 & 0.950 & 0.985 & 0.950 & 7.7\\
\midrule
Null & $N=10$, $B=5$ & 0.105 & 0.095 & 0.260 & 0.991 & 0.991 & 0.949 & 5.3\\
 & $N=10$, $B=10$ & 0.073 & 0.066 & 0.180 & 0.993 & 0.992 & 0.949 & 5.3\\
 & $N=20$, $B=5$ & 0.074 & 0.062 & 0.260 & 0.998 & 0.997 & 0.947 & 9.2\\
 & $N=20$, $B=10$ & 0.051 & 0.044 & 0.181 & 0.997 & 0.996 & 0.949 & 9.2\\
\bottomrule\end{tabular}}\end{table}

%% file: tables/sim2_pc.tex
\begin{table}[tbp]\centering
\caption{Sensitivity to the clustering probability $p_c$ (Simulation study 2; each row averages 16 cells: 4 designs $\times$ $\rho\in\{0,0.4\}$ $\times$ nuisance effects zero or non-zero, \val{n.pcrow} datasets). H: hierarchical model (the clustering model with $p_c=0$); other columns: clustering model with the given $p_c$, where $p_c=1$ is complete pooling (one cluster). Coverage: mean over cells, with the lowest cell in parentheses. All models with AR(1) errors.}
\label{tab:pc}\footnotesize
\resizebox{\linewidth}{!}{\begin{tabular}{lcccccccccccc}\toprule
 & \multicolumn{6}{c}{RMSE} & \multicolumn{6}{c}{Coverage (lowest cell)}\\\cmidrule(lr){2-7}\cmidrule(lr){8-13}
Pattern & H & $0.1$ & $0.3$ & $0.5$ & $0.9$ & $1$ & H & $0.1$ & $0.3$ & $0.5$ & $0.9$ & $1$\\
\midrule
Tied & 0.266 & 0.239 & 0.239 & 0.241 & 0.254 & 0.969 & 0.949 (0.944) & 0.947 (0.938) & 0.936 (0.925) & 0.926 (0.910) & 0.883 (0.846) & 1.000 (1.000)\\
Continuous & 0.245 & 0.221 & 0.220 & 0.220 & 0.227 & 0.487 & 0.941 (0.932) & 0.945 (0.935) & 0.939 (0.933) & 0.934 (0.928) & 0.912 (0.890) & 1.000 (1.000)\\
Near-ties & 0.264 & 0.220 & 0.211 & 0.207 & 0.204 & 0.832 & 0.947 (0.942) & 0.959 (0.937) & 0.956 (0.931) & 0.952 (0.928) & 0.932 (0.902) & 1.000 (1.000)\\
Rare responders & 0.256 & 0.187 & 0.165 & 0.154 & 0.135 & 0.613 & 0.946 (0.934) & 0.971 (0.951) & 0.975 (0.957) & 0.977 (0.961) & 0.978 (0.960) & 1.000 (1.000)\\
Null & 0.094 & 0.083 & 0.083 & 0.083 & 0.081 & 0.097 & 0.994 (0.990) & 0.993 (0.988) & 0.993 (0.987) & 0.992 (0.987) & 0.992 (0.987) & 1.000 (1.000)\\
\midrule
All 80 cells & 0.225 & 0.190 & 0.183 & 0.181 & 0.180 & 0.600 & 0.956 (0.932) & 0.963 (0.935) & 0.960 (0.925) & 0.956 (0.910) & 0.939 (0.846) & 1.000 (1.000)\\
\bottomrule\end{tabular}}\end{table}

%% file: tables/sim2_ar1.tex
\begin{table}[tbp]\centering
\caption{Independent and autocorrelated errors in the data (Simulation study 2): every model fitted to data with independent errors ($\rho=0$) and to data with AR(1) errors, $\rho=0.4$, within each treatment period. Each entry averages 8 cells (4 designs $\times$ 2 nuisance settings, \val{n.arrow} datasets). H-ind, C-ind: hierarchical and clustering ($p_c=0.3$) models assuming independent errors; H, C: models with AR(1) errors, $\rho$ estimated, as in Table~\ref{tab:sim2}. RMSE, coverage and width (mean width of the 95\% credible intervals) refer to $\bm\beta$ and average all 4 designs; $\bar K_{10}$, $\bar K_{20}$: posterior mean number of clusters of $\bm\beta$ for $N=10$ and $N=20$ patients (prior means \val{prior.K10} and \val{prior.K20}).}
\label{tab:ar1}\footnotesize
\resizebox{\linewidth}{!}{\begin{tabular}{llcccccccccc}\toprule
 & & \multicolumn{5}{c}{Data: independent errors ($\rho=0$)} & \multicolumn{5}{c}{Data: AR(1) errors ($\rho=0.4$)}\\\cmidrule(lr){3-7}\cmidrule(lr){8-12}
Pattern & Model & RMSE & Coverage & Width & $\bar K_{10}$ & $\bar K_{20}$ & RMSE & Coverage & Width & $\bar K_{10}$ & $\bar K_{20}$\\
\midrule
Tied & H-ind & 0.214 & 0.950 & 0.85 & -- & -- & 0.323 & 0.834 & 0.91 & -- & --\\
 & H & 0.214 & 0.950 & 0.86 & -- & -- & 0.319 & 0.947 & 1.26 & -- & --\\
 & C-ind & 0.186 & 0.937 & 0.71 & 5.6 & 9.0 & 0.291 & 0.828 & 0.81 & 5.7 & 9.3\\
 & C & 0.187 & 0.938 & 0.71 & 5.6 & 9.0 & 0.291 & 0.934 & 1.10 & 5.5 & 9.1\\
\addlinespace
Continuous & H-ind & 0.204 & 0.944 & 0.80 & -- & -- & 0.297 & 0.844 & 0.86 & -- & --\\
 & H & 0.204 & 0.945 & 0.80 & -- & -- & 0.286 & 0.938 & 1.10 & -- & --\\
 & C-ind & 0.182 & 0.941 & 0.70 & 5.5 & 9.4 & 0.269 & 0.843 & 0.78 & 5.5 & 9.4\\
 & C & 0.182 & 0.941 & 0.70 & 5.5 & 9.4 & 0.257 & 0.938 & 0.99 & 5.4 & 9.3\\
\addlinespace
Near-ties & H-ind & 0.214 & 0.948 & 0.85 & -- & -- & 0.319 & 0.836 & 0.91 & -- & --\\
 & H & 0.214 & 0.949 & 0.85 & -- & -- & 0.315 & 0.946 & 1.24 & -- & --\\
 & C-ind & 0.160 & 0.958 & 0.67 & 5.2 & 8.9 & 0.271 & 0.854 & 0.79 & 5.4 & 9.2\\
 & C & 0.160 & 0.959 & 0.67 & 5.2 & 8.9 & 0.262 & 0.953 & 1.06 & 5.3 & 9.1\\
\addlinespace
Rare responders & H-ind & 0.209 & 0.947 & 0.83 & -- & -- & 0.309 & 0.841 & 0.89 & -- & --\\
 & H & 0.209 & 0.948 & 0.83 & -- & -- & 0.303 & 0.945 & 1.18 & -- & --\\
 & C-ind & 0.121 & 0.980 & 0.59 & 4.8 & 8.0 & 0.228 & 0.889 & 0.73 & 5.2 & 8.7\\
 & C & 0.121 & 0.980 & 0.59 & 4.8 & 8.0 & 0.209 & 0.970 & 0.93 & 5.1 & 8.6\\
\addlinespace
Null & H-ind & 0.075 & 0.995 & 0.49 & -- & -- & 0.184 & 0.929 & 0.69 & -- & --\\
 & H & 0.075 & 0.995 & 0.49 & -- & -- & 0.113 & 0.994 & 0.73 & -- & --\\
 & C-ind & 0.066 & 0.993 & 0.41 & 5.3 & 9.2 & 0.154 & 0.933 & 0.60 & 5.3 & 9.2\\
 & C & 0.066 & 0.994 & 0.42 & 5.3 & 9.2 & 0.099 & 0.992 & 0.62 & 5.3 & 9.2\\
\bottomrule\end{tabular}}\end{table}

%% file: tables/sim2_detect.tex
\begin{table}[tbp]\centering
\caption{Detecting responders (Simulation study 2): a patient is declared a responder if $P(\beta_i>0\mid\mathbf y)>0.95$. Rare responders: two of every ten patients have $\beta_i=1.5$, the others $\beta_i=0$; null: all $\beta_i=0$. Each entry averages 8 cells (4 designs $\times$ nuisance effects zero or non-zero, \val{n.arrow} datasets). NP: no-pooling reference; H-ind: hierarchical model assuming independent errors; H: hierarchical model; C-ind: clustering model ($p_c=0.3$) assuming independent errors; C: clustering model with $p_c=0.3$; all models other than H-ind and C-ind with AR(1) errors.}
\label{tab:detect}\footnotesize
\begin{tabular}{lccccc}\toprule
 & NP & H-ind & H & C-ind & C\\
\midrule
\multicolumn{6}{l}{\emph{True responders declared (sensitivity); rare responders}}\\
\quad $\rho=0$ & 1.000 & 1.000 & 1.000 & 1.000 & 1.000\\
\quad $\rho=0.4$ & 0.993 & 0.998 & 0.987 & 0.998 & 0.991\\
\addlinespace
\multicolumn{6}{l}{\emph{Patients with no effect declared responders (false-positive rate)}}\\
\quad Rare responders, $\rho=0$ & 0.050 & 0.059 & 0.058 & 0.024 & 0.024\\
\quad Rare responders, $\rho=0.4$ & 0.049 & 0.136 & 0.058 & 0.095 & 0.032\\
\quad Null, $\rho=0$ & 0.049 & 0.010 & 0.010 & 0.012 & 0.012\\
\quad Null, $\rho=0.4$ & 0.050 & 0.064 & 0.010 & 0.060 & 0.013\\
\bottomrule\end{tabular}\end{table}

%% file: tables/convergence.tex
\begin{table}[tbp]\centering
\caption{Convergence diagnostics. Four chains of \val{run.iter} iterations (first half discarded) on 25 datasets per design (5 patterns $\times$ 5 datasets, 4 designs, \val{conv.ndata} datasets in all). Worst split $\hat R$ over all datasets for the $\beta_i$ (maximum over patients), for the between-patient scale ($\sigma_\beta$ or $\tau_\beta$) and for the number of clusters $K$; smallest effective sample size (ESS, summed over the four chains); percentage of datasets with $\hat R>1.01$ for some $\beta_i$. Last column: 5th percentile, over the \val{n.s2} single-chain fits of each model in Simulation study 2, of the smallest ESS over the $\beta_i$ (\val{run.keep} retained draws).}
\label{tab:conv}\footnotesize
\resizebox{\linewidth}{!}{\begin{tabular}{lccccccc}\toprule
Model & $\hat R$ ($\beta$) & $\hat R$ (scale) & $\hat R$ ($K$) & ESS ($\beta$) & ESS (scale) & $\hat R>1.01$ & Single-chain ESS\\
\midrule
Hierarchical & 1.004 & 1.010 & -- & 1{,}796 & 997 & 0\% & 543\\
Clustering, $p_c=0.3$ & 1.008 & 1.006 & 1.003 & 1{,}000 & 1{,}570 & 0\% & 357\\
Clustering, $p_c=0.9$ & 1.028 & 1.003 & 1.006 & 729 & 2{,}828 & 3\% & 243\\
\bottomrule\end{tabular}}\end{table}

%% file: tables/app_table.tex
\begin{table}[tbp]\centering
\caption{Raynaud data (placebo vs.\ sildenafil 40\,mg; 38 patients). Posterior means with 95\% credible intervals. $\bar\beta$: average of the 38 patient effects. $\beta_{31}$, $\beta_{32}$: the patients with the most negative and the most positive separate estimates. Width: mean width of the 95\% intervals of the $\beta_i$. $n_{95}$: number of patients whose 95\% interval excludes zero. $K_\beta$: posterior mean number of clusters of $\bm\beta$.
 No pooling: hierarchical model with the between-patient variances fixed at 25.
 Complete pooling: clustering model with $p_c=1$ (one cluster: one baseline and one treatment effect shared by all patients).
}
\label{tab:app}\footnotesize
\resizebox{\linewidth}{!}{\begin{tabular}{lccccccc}\toprule
Model & $\bar\beta$ & $\beta_{31}$ & $\beta_{32}$ & Width & $n_{95}$ & $\rho$ & $K_\beta$ \\\midrule
\multicolumn{8}{l}{\emph{Independent errors}}\\
Hierarchical & $-0.08\ (-0.30,\ 0.08)$ & $-0.16\ (-0.60,\ 0.13)$ & $0.00\ (-0.31,\ 0.47)$ & 0.64 & 0 & -- & --\\
Clustering ($p_c=0.3$) & $-0.08\ (-0.23,\ 0.06)$ & $-0.14\ (-0.54,\ 0.13)$ & $-0.01\ (-0.30,\ 0.43)$ & 0.63 & 0 & -- & 15.4\\
No pooling & $-0.09\ (-0.24,\ 0.07)$ & $-1.50\ (-2.64,\ -0.36)$ & $1.13\ (-0.04,\ 2.31)$ & 1.95 & 1 & -- & --\\
Complete pooling ($p_c=1$) & $-0.07\ (-0.29,\ 0.14)$ & $-0.07\ (-0.29,\ 0.14)$ & $-0.07\ (-0.29,\ 0.14)$ & 0.42 & 0 & -- & 1.0\\
\midrule
\multicolumn{8}{l}{\emph{AR(1) errors within treatment weeks}}\\
Hierarchical & $-0.09\ (-0.32,\ 0.11)$ & $-0.13\ (-0.51,\ 0.19)$ & $-0.03\ (-0.34,\ 0.39)$ & 0.65 & 0 & 0.22 & --\\
Clustering ($p_c=0.3$) & $-0.08\ (-0.27,\ 0.12)$ & $-0.11\ (-0.47,\ 0.17)$ & $-0.05\ (-0.34,\ 0.31)$ & 0.63 & 0 & 0.22 & 15.4\\
No pooling & $-0.09\ (-0.28,\ 0.10)$ & $-1.51\ (-2.89,\ -0.10)$ & $1.30\ (-0.09,\ 2.71)$ & 2.38 & 1 & 0.23 & --\\
Complete pooling ($p_c=1$) & $-0.09\ (-0.43,\ 0.26)$ & $-0.09\ (-0.43,\ 0.26)$ & $-0.09\ (-0.43,\ 0.26)$ & 0.69 & 0 & 0.58 & 1.0\\
\bottomrule\end{tabular}}\end{table}

%% file: tables/supp_sim2_nuis.tex
\begin{table}[tbp]\centering
\caption{Nuisance parameters, independent errors in the data (Simulation study 2; each row averages the 5 patterns of $\bm\beta$, \val{n.nurow} datasets). RMSE and coverage of the 95\% credible intervals with non-zero nuisance effects ($\alpha=0.2$, $\delta=0.3$, $\bm\gamma=\bm\gamma^*$; for $\bm\gamma$ and $\bm\mu$ averaged over the components; for $\sigma^2$ the true value is 1). Inclusion: posterior probability that a nuisance effect is included by its spike-and-slab prior, when it is non-zero and when it is zero. H: hierarchical; C: clustering with $p_c=0.3$; both with AR(1) errors.}
\label{tab:nuis}\footnotesize
\resizebox{\linewidth}{!}{\begin{tabular}{llcccccccc}\toprule
 & & \multicolumn{2}{c}{RMSE} & \multicolumn{2}{c}{Coverage} & \multicolumn{2}{c}{Inclusion, non-zero} & \multicolumn{2}{c}{Inclusion, zero}\\\cmidrule(lr){3-4}\cmidrule(lr){5-6}\cmidrule(lr){7-8}\cmidrule(lr){9-10}
Parameter & Design & H & C & H & C & H & C & H & C\\
\midrule
Time trend $\alpha$ & $N=10$, $B=5$ & 0.024 & 0.024 & 0.955 & 0.954 & 1.00 & 1.00 & 0.01 & 0.01\\
 & $N=10$, $B=10$ & 0.017 & 0.017 & 0.953 & 0.953 & 1.00 & 1.00 & 0.01 & 0.01\\
 & $N=20$, $B=5$ & 0.017 & 0.017 & 0.951 & 0.951 & 1.00 & 1.00 & 0.01 & 0.01\\
 & $N=20$, $B=10$ & 0.012 & 0.012 & 0.949 & 0.950 & 1.00 & 1.00 & 0.00 & 0.00\\
\addlinespace
Period $\delta$ & $N=10$, $B=5$ & 0.177 & 0.172 & 0.804 & 0.814 & 0.60 & 0.62 & 0.02 & 0.02\\
 & $N=10$, $B=10$ & 0.083 & 0.080 & 0.933 & 0.935 & 0.94 & 0.95 & 0.02 & 0.02\\
 & $N=20$, $B=5$ & 0.092 & 0.082 & 0.922 & 0.931 & 0.92 & 0.94 & 0.02 & 0.02\\
 & $N=20$, $B=10$ & 0.043 & 0.042 & 0.949 & 0.948 & 1.00 & 1.00 & 0.01 & 0.01\\
\addlinespace
Blocks $\bm\gamma$ & $N=10$, $B=5$ & 0.228 & 0.227 & 0.753 & 0.752 & 0.60 & 0.60 & 0.03 & 0.03\\
 & $N=10$, $B=10$ & 0.219 & 0.219 & 0.728 & 0.729 & 0.62 & 0.62 & 0.02 & 0.02\\
 & $N=20$, $B=5$ & 0.164 & 0.164 & 0.781 & 0.780 & 0.76 & 0.76 & 0.02 & 0.02\\
 & $N=20$, $B=10$ & 0.162 & 0.161 & 0.753 & 0.753 & 0.76 & 0.76 & 0.02 & 0.02\\
\addlinespace
Baselines $\bm\mu$ & $N=10$, $B=5$ & 0.261 & 0.235 & 0.902 & 0.883 & -- & -- & -- & --\\
 & $N=10$, $B=10$ & 0.214 & 0.198 & 0.855 & 0.816 & -- & -- & -- & --\\
 & $N=20$, $B=5$ & 0.217 & 0.166 & 0.925 & 0.906 & -- & -- & -- & --\\
 & $N=20$, $B=10$ & 0.178 & 0.147 & 0.891 & 0.831 & -- & -- & -- & --\\
\addlinespace
Error variance $\sigma^2$ & $N=10$, $B=5$ & 0.063 & 0.062 & 0.943 & 0.946 & -- & -- & -- & --\\
 & $N=10$, $B=10$ & 0.043 & 0.043 & 0.941 & 0.941 & -- & -- & -- & --\\
 & $N=20$, $B=5$ & 0.042 & 0.042 & 0.947 & 0.945 & -- & -- & -- & --\\
 & $N=20$, $B=10$ & 0.029 & 0.029 & 0.949 & 0.950 & -- & -- & -- & --\\
\bottomrule\end{tabular}}\end{table}

%% file: tables/supp_sim2_nuis_ar.tex
\begin{table}[tbp]\centering
\caption{Nuisance parameters, autocorrelated errors in the data ($\rho=0.4$, non-zero nuisance effects; Simulation study 2, averaged over the 4 designs and 5 patterns, \val{n.nuarow} datasets). H-ind, C-ind: hierarchical and clustering ($p_c=0.3$) models assuming independent errors; H, C: the same models with AR(1) errors. The innovation variance of the data is 1 and their marginal variance $1/(1-\rho^2)=1.19$.}
\label{tab:nuis_ar}\footnotesize
\resizebox{\linewidth}{!}{\begin{tabular}{lcccccccc}\toprule
 & \multicolumn{4}{c}{RMSE} & \multicolumn{4}{c}{Coverage}\\\cmidrule(lr){2-5}\cmidrule(lr){6-9}
Parameter & H-ind & H & C-ind & C & H-ind & H & C-ind & C\\
\midrule
Time trend $\alpha$ & 0.023 & 0.023 & 0.023 & 0.023 & 0.900 & 0.952 & 0.901 & 0.951\\
Period $\delta$ & 0.146 & 0.182 & 0.144 & 0.179 & 0.760 & 0.785 & 0.765 & 0.789\\
Blocks $\bm\gamma$ & 0.239 & 0.247 & 0.239 & 0.247 & 0.623 & 0.747 & 0.624 & 0.746\\
Baselines $\bm\mu$ & 0.298 & 0.294 & 0.258 & 0.249 & 0.788 & 0.915 & 0.770 & 0.892\\
\addlinespace
$\sigma^2$, posterior mean & 1.162 & 1.008 & 1.166 & 1.008 &  &  &  & \\
\bottomrule\end{tabular}}\end{table}

%% file: tables/supp_sim2_pc_design.tex
\begin{table}[tbp]\centering
\caption{Sensitivity to the clustering probability $p_c$, by design (Simulation study 2; each row averages 4 cells, $\rho\in\{0,0.4\}$ $\times$ nuisance effects zero or non-zero, \val{n.pcdrow} datasets). H: hierarchical model (the clustering model with $p_c=0$); other columns: clustering model with the given $p_c$, where $p_c=1$ is complete pooling (one cluster). The lowest RMSE among the values of $p_c$ is in bold. All models with AR(1) errors.}
\label{tab:pc_design}\footnotesize
\resizebox{\linewidth}{!}{\begin{tabular}{llcccccccccccc}\toprule
 & & \multicolumn{6}{c}{RMSE} & \multicolumn{6}{c}{Coverage}\\\cmidrule(lr){3-8}\cmidrule(lr){9-14}
Pattern & Design & H & $0.1$ & $0.3$ & $0.5$ & $0.9$ & $1$ & H & $0.1$ & $0.3$ & $0.5$ & $0.9$ & $1$\\
\midrule
Tied & $N=10$, $B=5$ & 0.312 & \textbf{0.296} & 0.300 & 0.305 & 0.330 & 0.977 & 0.946 & 0.940 & 0.929 & 0.918 & 0.871 & 1.000\\
 & $N=10$, $B=10$ & 0.223 & \textbf{0.206} & 0.209 & 0.214 & 0.236 & 0.968 & 0.950 & 0.945 & 0.929 & 0.916 & 0.857 & 1.000\\
 & $N=20$, $B=5$ & 0.309 & 0.270 & \textbf{0.266} & \textbf{0.266} & 0.269 & 0.968 & 0.948 & 0.948 & 0.939 & 0.931 & 0.899 & 1.000\\
 & $N=20$, $B=10$ & 0.221 & 0.183 & 0.179 & \textbf{0.178} & 0.182 & 0.965 & 0.951 & 0.956 & 0.946 & 0.938 & 0.903 & 1.000\\
\addlinespace
Continuous & $N=10$, $B=5$ & 0.281 & 0.262 & \textbf{0.261} & 0.263 & 0.271 & 0.491 & 0.937 & 0.939 & 0.935 & 0.929 & 0.908 & 1.000\\
 & $N=10$, $B=10$ & 0.212 & \textbf{0.195} & 0.196 & 0.199 & 0.209 & 0.475 & 0.941 & 0.943 & 0.936 & 0.929 & 0.899 & 1.000\\
 & $N=20$, $B=5$ & 0.278 & 0.245 & \textbf{0.241} & \textbf{0.241} & 0.243 & 0.495 & 0.940 & 0.946 & 0.942 & 0.938 & 0.923 & 1.000\\
 & $N=20$, $B=10$ & 0.209 & 0.181 & \textbf{0.179} & \textbf{0.179} & 0.184 & 0.488 & 0.947 & 0.951 & 0.945 & 0.939 & 0.919 & 1.000\\
\addlinespace
Near-ties & $N=10$, $B=5$ & 0.313 & 0.284 & 0.278 & \textbf{0.276} & 0.279 & 0.853 & 0.943 & 0.944 & 0.938 & 0.933 & 0.909 & 1.000\\
 & $N=10$, $B=10$ & 0.221 & 0.188 & 0.180 & 0.177 & \textbf{0.176} & 0.843 & 0.949 & 0.956 & 0.953 & 0.947 & 0.917 & 1.000\\
 & $N=20$, $B=5$ & 0.304 & 0.246 & 0.233 & 0.227 & \textbf{0.218} & 0.818 & 0.947 & 0.964 & 0.964 & 0.962 & 0.954 & 1.000\\
 & $N=20$, $B=10$ & 0.219 & 0.164 & 0.152 & 0.147 & \textbf{0.141} & 0.814 & 0.950 & 0.970 & 0.968 & 0.965 & 0.946 & 1.000\\
\addlinespace
Rare responders & $N=10$, $B=5$ & 0.302 & 0.243 & 0.220 & 0.208 & \textbf{0.190} & 0.623 & 0.941 & 0.962 & 0.967 & 0.969 & 0.969 & 1.000\\
 & $N=10$, $B=10$ & 0.217 & 0.158 & 0.138 & 0.128 & \textbf{0.110} & 0.611 & 0.949 & 0.972 & 0.976 & 0.978 & 0.979 & 1.000\\
 & $N=20$, $B=5$ & 0.291 & 0.212 & 0.187 & 0.174 & \textbf{0.150} & 0.611 & 0.946 & 0.970 & 0.975 & 0.977 & 0.979 & 1.000\\
 & $N=20$, $B=10$ & 0.214 & 0.135 & 0.116 & 0.107 & \textbf{0.090} & 0.606 & 0.949 & 0.979 & 0.983 & 0.984 & 0.985 & 1.000\\
\addlinespace
Null & $N=10$, $B=5$ & 0.128 & 0.116 & 0.116 & 0.115 & \textbf{0.111} & 0.137 & 0.991 & 0.990 & 0.990 & 0.989 & 0.989 & 1.000\\
 & $N=10$, $B=10$ & 0.091 & 0.083 & 0.082 & 0.082 & \textbf{0.079} & 0.093 & 0.992 & 0.991 & 0.991 & 0.990 & 0.991 & 1.000\\
 & $N=20$, $B=5$ & 0.092 & \textbf{0.077} & 0.078 & 0.078 & 0.079 & 0.094 & 0.997 & 0.996 & 0.995 & 0.995 & 0.995 & 1.000\\
 & $N=20$, $B=10$ & 0.065 & \textbf{0.055} & \textbf{0.055} & 0.056 & 0.056 & 0.064 & 0.997 & 0.995 & 0.995 & 0.994 & 0.994 & 1.000\\
\bottomrule\end{tabular}}\end{table}

%% file: tables/supp_sim2_ar1_design.tex
\begin{table}[tbp]\centering
\caption{Autocorrelated errors in the data ($\rho=0.4$), by design (Simulation study 2; each row averages 2 cells, nuisance effects zero or non-zero, \val{n.ardrow} datasets). H-ind, C-ind: hierarchical and clustering ($p_c=0.3$) models assuming independent errors; H, C: the same models with AR(1) errors. RMSE, coverage and width (mean width of the 95\% credible intervals) refer to $\bm\beta$. With independent data the two versions of each model are practically identical (Table~4), so that half is not repeated here.}
\label{tab:ar1_design}\footnotesize
\resizebox{\linewidth}{!}{\begin{tabular}{llcccccccccccc}\toprule
 & & \multicolumn{4}{c}{RMSE} & \multicolumn{4}{c}{Coverage} & \multicolumn{4}{c}{Width}\\\cmidrule(lr){3-6}\cmidrule(lr){7-10}\cmidrule(lr){11-14}
Pattern & Design & H-ind & H & C-ind & C & H-ind & H & C-ind & C & H-ind & H & C-ind & C\\
\midrule
Tied & $N=10$, $B=5$ & 0.376 & 0.373 & 0.356 & 0.363 & 0.834 & 0.944 & 0.818 & 0.928 & 1.07 & 1.48 & 0.98 & 1.35\\
 & $N=10$, $B=10$ & 0.271 & 0.267 & 0.252 & 0.252 & 0.830 & 0.949 & 0.815 & 0.930 & 0.77 & 1.07 & 0.69 & 0.95\\
 & $N=20$, $B=5$ & 0.376 & 0.369 & 0.330 & 0.327 & 0.836 & 0.946 & 0.837 & 0.937 & 1.06 & 1.45 & 0.93 & 1.24\\
 & $N=20$, $B=10$ & 0.270 & 0.266 & 0.228 & 0.220 & 0.835 & 0.949 & 0.844 & 0.942 & 0.76 & 1.05 & 0.65 & 0.86\\
\addlinespace
Continuous & $N=10$, $B=5$ & 0.341 & 0.326 & 0.316 & 0.303 & 0.842 & 0.932 & 0.839 & 0.933 & 1.00 & 1.25 & 0.92 & 1.15\\
 & $N=10$, $B=10$ & 0.254 & 0.250 & 0.237 & 0.232 & 0.839 & 0.936 & 0.834 & 0.935 & 0.73 & 0.97 & 0.67 & 0.88\\
 & $N=20$, $B=5$ & 0.338 & 0.321 & 0.299 & 0.281 & 0.851 & 0.935 & 0.854 & 0.938 & 0.99 & 1.22 & 0.88 & 1.09\\
 & $N=20$, $B=10$ & 0.254 & 0.246 & 0.224 & 0.212 & 0.843 & 0.946 & 0.844 & 0.944 & 0.73 & 0.96 & 0.65 & 0.83\\
\addlinespace
Near-ties & $N=10$, $B=5$ & 0.373 & 0.371 & 0.338 & 0.340 & 0.831 & 0.942 & 0.834 & 0.934 & 1.06 & 1.45 & 0.96 & 1.30\\
 & $N=10$, $B=10$ & 0.267 & 0.265 & 0.229 & 0.227 & 0.838 & 0.946 & 0.846 & 0.950 & 0.76 & 1.06 & 0.67 & 0.91\\
 & $N=20$, $B=5$ & 0.368 & 0.361 & 0.310 & 0.290 & 0.838 & 0.945 & 0.862 & 0.959 & 1.04 & 1.41 & 0.91 & 1.19\\
 & $N=20$, $B=10$ & 0.267 & 0.262 & 0.208 & 0.191 & 0.837 & 0.949 & 0.875 & 0.968 & 0.76 & 1.04 & 0.63 & 0.82\\
\addlinespace
Rare responders & $N=10$, $B=5$ & 0.360 & 0.357 & 0.289 & 0.280 & 0.840 & 0.938 & 0.875 & 0.960 & 1.03 & 1.36 & 0.89 & 1.18\\
 & $N=10$, $B=10$ & 0.261 & 0.259 & 0.191 & 0.170 & 0.838 & 0.947 & 0.884 & 0.974 & 0.75 & 1.03 & 0.62 & 0.80\\
 & $N=20$, $B=5$ & 0.354 & 0.341 & 0.262 & 0.243 & 0.843 & 0.944 & 0.894 & 0.967 & 1.02 & 1.33 & 0.84 & 1.05\\
 & $N=20$, $B=10$ & 0.260 & 0.253 & 0.171 & 0.142 & 0.844 & 0.948 & 0.903 & 0.982 & 0.75 & 1.00 & 0.57 & 0.70\\
\addlinespace
Null & $N=10$, $B=5$ & 0.228 & 0.154 & 0.200 & 0.138 & 0.916 & 0.991 & 0.917 & 0.988 & 0.84 & 0.94 & 0.75 & 0.83\\
 & $N=10$, $B=10$ & 0.159 & 0.109 & 0.140 & 0.098 & 0.923 & 0.991 & 0.925 & 0.990 & 0.59 & 0.67 & 0.53 & 0.59\\
 & $N=20$, $B=5$ & 0.206 & 0.110 & 0.162 & 0.093 & 0.936 & 0.996 & 0.946 & 0.995 & 0.79 & 0.77 & 0.66 & 0.62\\
 & $N=20$, $B=10$ & 0.143 & 0.078 & 0.113 & 0.066 & 0.939 & 0.996 & 0.945 & 0.994 & 0.56 & 0.54 & 0.46 & 0.44\\
\bottomrule\end{tabular}}\end{table}